%% file: main.tex
\def\combinedbuild{}
  \documentclass[10pt,conference]{IEEEtran}

\input{preamble.tex}

\begin{document}
\bstctlcite{IEEEexample:BSTcontrol}

\title{Beyond GPU memory at in-core speed: streaming PDE solvers from near-node flash}

\author{\IEEEauthorblockN{Spencer~H.~Bryngelson}
\IEEEauthorblockA{Oden Institute for Computational Engineering and Sciences and Walker Department of Mechanical Engineering\\
The University of Texas at Austin, Austin, TX, USA\\
shb@utexas.edu}}

\IEEEtitleabstractindextext{%
\begin{abstract}
Large time-advanced PDE simulations on GPU devices are often limited by the device memory.
On El~Capitan-class systems, each CPU--GPU device (APU) has a unified HBM pool.
Critically, each 16-node chassis shares a near-node flash device, called a Rabbit, with about 4 times more memory of the nodes it serves.
We present a streaming approach that keeps the solver state on the near-node flash and demonstrate it on the compressible Euler and acoustic wave equations.
Temporal blocking with skewed tiles advances each block several time steps for each flash read.
The temporal blocking factor needed to hide the I/O follows from a balance of compute rate and flash bandwidth.
Compressed storage uses 8~bits per value, allocated on the GPU by rate and distortion.
Results show that a compressible fluid flow solver on a 4-way MI300A node holds 21.8 times its in-core capacity while executing at 96\% of in-core speed in fp32, and 100 times at 94\% when the state is compressed.
From 1 to 256~nodes, the compressible flow solver with compressed storage executes at 82--89\% of in-core speed.
A second solver, simulating the acoustic wave equation, demonstrates flexibility of the approach and executes at about 90\% of in-core speed.
A cost model, built from instrumented devices, is predictive; the time of a tile sweep for both equations matches to within 11\%.
\end{abstract}

}

\maketitle
\IEEEdisplaynontitleabstractindextext
{\renewcommand\thefootnote{}\footnotetext{Code: \url{https://github.com/sbryngelson/streaming-pde}}}

\section{Introduction}\label{sec:intro}

\IEEEPARstart{T}{he} number of cells in a grid-based GPU simulation is often limited to the device memory.
Explicit stencil methods advance each grid cell from neighbor data and underlie simulation of fluid dynamics, weather and climate, seismic imaging, plasma physics, and various other examples~\cite{wilfong2025simulating,klower2022fluid,alturkestani2019mlbs}.
The largest of these simulations have kept their state in device memory for performance purposes.
For example, partial differential equation (PDE) solves in fluid dynamics have surpassed 200 trillion grid points on OLCF~Frontier with fp16 storage~\cite{wilfong2025simulating}, and spectral turbulence simulations have used up to 35 trillion points in GPU-only memory on the same machine~\cite{yeung2025small}.

\begin{figure*}[t]
  \def\figdir{figs/positioning}\input{figs/positioning/body.tex}
  \caption{
    Out-of-core stencil and CFD results by oversubscription and fraction of in-core speed.
    Prior work streams through host DRAM (circles) or flash (squares); the shaded area is the best prior speed at fixed oversubscription.
    Here we stream from near-node flash on one node (\cref{sec:eval-node}) and on 256~nodes (\cref{sec:eval-scale}).
  }
  \label{fig:positioning}
\end{figure*}
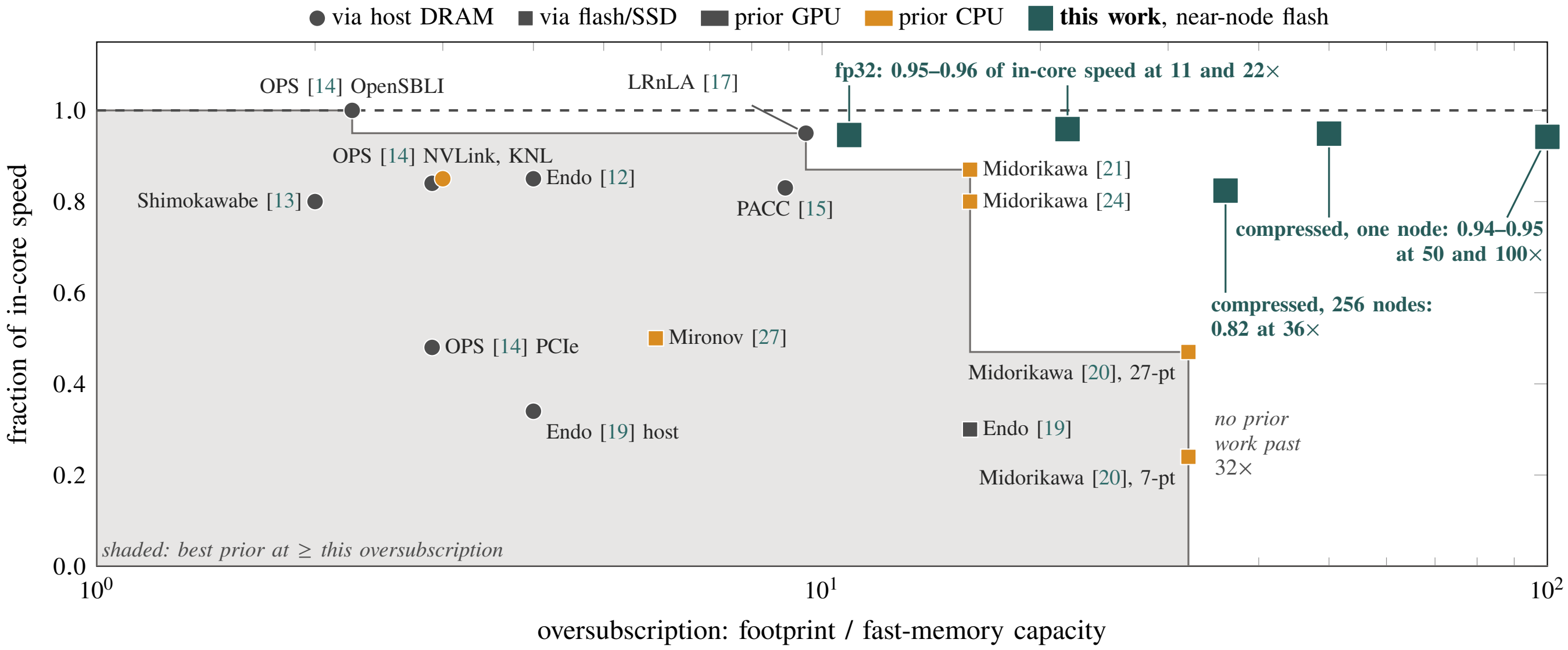

Out-of-core methods store the state in a larger, slower tier and stream the part being computed through faster memory.
Temporal blocking advances a block several time steps each time it is loaded and reuses each byte moved to the fast memory~\cite{leiserson1997efficient,wonnacott2000using,krishnamoorthy2007effective,matsumura2020an5d,zhang2023revisiting}.
GPU PDE stencil codes can stream data from host DRAM to enable larger simulations~\cite{jin2013parallel,jin2013multi,endo2015realizing,shimokawabe2017stencil,reguly2017beyond,miki2019pacc,shen2025synergy,perepelkina2021extending}.
Solvers that stream from flash handle larger problems but run slower~\cite{endo2016realizing}.
For example, a GPU stencil code on Optane ran at \SI{30}{\percent} of its in-core speed at 16 times the device memory~\cite{endo2018applying}.
CPU nodes with local flash ran at \SIrange{24}{87}{\percent} of in-core speed~\cite{midorikawa2014evaluation,midorikawa2015locality,midorikawa2016evaluation,midorikawa2016blktune,midorikawa2017highly,endo2019software}, and a spectral simulation on Fugaku spent \SI{3500}{\second} of \SI{5100}{\second} in I/O~\cite{hatanaka2024file}.
The state of a Godunov-type gas dynamics code was also paged from Optane drives without temporal blocking~\cite{mironov2018evaluation}.
For $6\times$ oversubscription, the code ran at about \SI{50}{\percent} of its in-core speed.
\Cref{fig:positioning} shows the above by oversubscription and fraction of in-core speed.
Here, oversubscription is the in-core memory footprint divided by the fast memory that the solver streams through.
To our knowledge no simulation has exceeded $32\times$ oversubscription, nor $16\times$ at more than \SI{50}{\percent} of the compute device's in-core speed.
These solvers largely solve linear stencils or use lattice Boltzmann or spectral methods.
Among nonlinear solvers, CloverLeaf and OpenSBLI streamed from host memory at below $3\times$ oversubscription with at most 3 time steps per load~\cite{reguly2017beyond}.
Flash I/O is hidden when each block advances many more time steps per load.
The wide halo regions of high-order schemes makes deep blocking costly in recomputation and fast memory.

PDE solvers that outgrow device memory, including the largest CFD runs, most often spill to host DDR memory through unified memory.
However, orchestrating the spilling requires a careful engineering effort to prevent page fault stalls~\cite{wilfong2025simulating,schieffer2024harnessing}.
El~Capitan-class nodes, investigated herein, have no DDR but rather a single HBM pool for CPU- and GPU-cores~\cite{wahlgren2025dissecting}.
Crucially, a Rabbit with 16 NVMe flash drives can serve each 16-node chassis over near-node PCIe and holds about 4 times the HBM of the served nodes~\cite{behlendorf2023rabbit,harr2025rocks}.

\begin{figure*}[t]
  \includegraphics{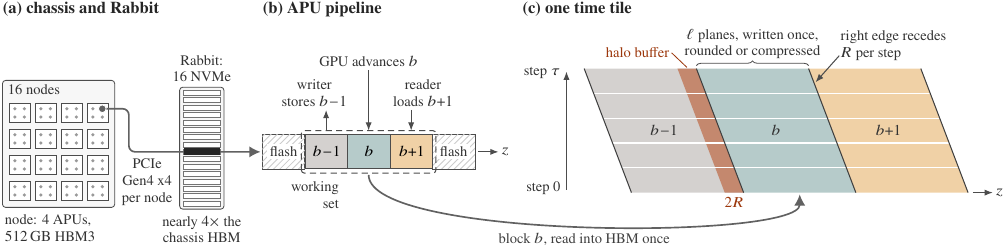}
  \caption{The design at three scales.
    (a) A Rabbit can hold the state of a 16-node chassis.
    (b) APU pipeline: threads write block $b-1$ and read block $b+1$ while the GPU advances block $b$.
    (c) One time tile: read into HBM once, advanced $\tau$ steps, written back.
    Blocks tile space and time.
    A block takes its left edge at every step from the halo buffer of the prior block (\cref{sec:design-skew}).
  }
  \label{fig:concept}
\end{figure*}

In this work, we keep the full state of a solver on near-node flash and stream it through the HBM of MI300A APUs (\cref{fig:concept}).
We demonstrate this approach for a high-order finite-volume solver of the compressible Euler equations and for an eighth-order solver of the acoustic wave equation.
Temporal blocking with skewed tiles reads each block into HBM once and advances it $\tau$ time steps, a \textit{time tile}, before writing it back to flash (\cref{fig:concept}c).
Here, $\tau$ is the \textit{temporal blocking factor}.
Thus, the state passes through flash once every $\tau$ steps instead of once per step.
For $\beta$ stored bytes per cell, the I/O is hidden behind the computation when $\tau \ge 2\beta\,r_c/(S_{rw}(m)/m)$ (\cref{eq:hide}).
Here, $r_c$ is the compute rate per node, and $S_{rw}(m)/m$ is the flash bandwidth per node when $m$ nodes share a Rabbit.

Since the flash bandwidth per node is smaller when more nodes share a Rabbit, I/O and compute contention also determines how many nodes can (or should) share one.
Following this, we construct a cost model from measured parts to predict the time of a \textit{tile sweep}, one time tile for every block of a rank (\cref{sec:design,sec:model}).
The factor $\tau$ also sets the error of fp16 and compressed storage.
The solver state is best kept in fp32 for the $\tau$ steps of a time tile and rounded to its storage format every $\tau$ steps since the rounding error grows with the number of roundings~\cite{croci2022effects,klower2022fluid}.

We also consider compressed storage in the fixed-size slots of fixed-rate zfp~\cite{lindstrom2014fixed}.
Within each slot, the bits are allocated among the transform blocks on the GPU by their rate--distortion trade-off (\cref{sec:compression}).
The design only requires that the explicit steps read a fixed number of planes on each domain side.
Thus, it applies to various other numerical schemes: finite-difference, finite-volume, lattice Boltzmann, local discontinuous Galerkin, and so on.
Two PDEs are used to stress the method, system performance, and cost model.
A compressible flow case is nonlinear and here includes an elliptic sub-solve, entailing a halo width of 12~planes per time step.
The wave equation is linear but advances 10 times as many cells per second and thus needs a larger $\tau$ of about 190 to hide the I/O.
The compressible flow solver is also demonstrated for decaying turbulence on \num{9.3e12} cells (\cref{sec:eval-scale}).
Further, the design and the cost model are tested on a node with discrete GPUs and a node-local NVMe drive (\cref{sec:eval-second}).

\section{Instrumented hardware}\label{sec:platform}

We measure on LLNL Tuolumne, the open sibling machine to El~Capitan.
Tuolumne comprises \num{1144}~nodes~\cite{llnl2026tuolumne}, and 256 are used for the demonstrations herein.
The nodes and Rabbits of Tuolumne match those of El~Capitan~\cite{llnl2026ats4}, which has \num{11264} nodes and 704~Rabbits~\cite{lockwood2026elcapitan}.

Each Tuolumne node has 4~AMD MI300A APUs~\cite{smith2024realizing}, whose CPU and GPU units share a single \SI{128}{\giga\byte} HBM3 pool.
The compute nodes of each 16-node chassis share one Rabbit~\cite{behlendorf2023rabbit} with 16 NVMe drives of \SI{1.92}{\tera\byte} each~\cite{harr2025rocks} and access it over a PCIe Gen4~x4 link.
A Rabbit allocates \SI{24}{\tebi\byte} in total and at most \SI{4}{\tebi\byte} to one node.
When $m$ nodes of one or more users share a Rabbit, each node holds $\min(\SI{4}{\tebi\byte},\,\SI{24}{\tebi\byte}/m)$, which is \SI{1.5}{\tebi\byte} for a full chassis.

The in-core mode keeps the rank domain in HBM and performs no I/O.
Our in-core cases store the state, the Runge--Kutta stages, the fluxes, and an auxiliary field in \SI{72}{\byte} per cell, so the in-core capacity of one El~Capitan-class node is about \num{6.7e9} cells.

\section{Design}\label{sec:design}

\subsection{Governing equations and numerical method}\label{sec:design-scheme}

We solve the compressible Euler equations with information geometric regularization (IGR), following the MFC implementation of the known-largest CFD simulation~\cite{wilfong2025simulating}.
IGR adds an entropic pressure $\Sigma$ to the pressure, so that shocks are represented without nonlinear numerical schemes or added diffusion~\cite{cao2026information,radhakrishnan2026shocks,wilfong2025simulating}.
Here, $\Sigma$ satisfies a grid-local elliptic equation solved approximately with $n_\mathrm{jac}=2$ Jacobi iterations per step.
The equations are discretized and solved with a 5th-order accurate finite-volume scheme, Rusanov numerical flux, and third-order accurate SSP Runge--Kutta (RK) time stepping~\cite{radhakrishnan2026shocks,wilfong2025simulating}.
The halo width of a step is the number of planes that it reads on each side,
\begin{equation}
  R = 3\cdot 3 + n_\mathrm{jac} + 1 = 12 .
  \label{eq:reach}
\end{equation}
The terms count 3~RK stages of stencil radius 3, one plane per Jacobi iteration, and one plane for $\Sigma$.
The kernels are fused to keep intermediate values on device.

\subsection{Streaming scheme}\label{sec:design-window}

The ranks form a periodic $p_x\times p_y$ grid, with each rank holding a $n_{xi}\times n_{yi}\times n_z$ cell pencil.
The pencils are kept in one file on the node's Rabbit and streamed in $z$, so ranks exchange no $z$-planes.
The file stores the field variables in fixed-size slots at fixed offsets, so any thread can read or write any plane.
A cell occupies \SI{24}{\byte} in fp32 and \SI{6}{\byte} in compressed storage, which is encoded on the GPU with zfp~\cite{lindstrom2014fixed} in 4-plane batches (\cref{sec:compression}).

A tile sweep visits the planes of a rank in blocks of $\ell$ interior planes and advances each block $\tau$ steps before it is written back.
Each APU (MI300A) keeps the computed block and its planes in its HBM working set, whose size $H$ limits the length of a block and thus $\tau$.

In overlapped tiling, a block reads and recomputes $R\,\tau$ halo planes on each side, so the blocks are independent.
The working set holds
\begin{equation}
  W = \frac{H}{\beta_w (a+2R)^2} = \ell + 2R\,\tau
  \label{eq:window}
\end{equation}
planes.
Here, $a=\sqrt{n_{xi}n_{yi}}$ is the edge of the rank cross-section.
The working set keeps 48~fp32 values per cell in host and device buffers, so $\beta_w=\SI{192}{\byte}$, and takes $H=\SI{105}{\gibi\byte}$ of the \SI{128}{\giga\byte} MI300A HBM.

Overlapped tiling requires $\ell\ge R\,\tau$ \supp{supp:impl-design}, so wide cross-sections leave room for only a small $\tau$, $a \le \sqrt{H/(3\beta_w R\,\tau)} - 2R$.
For $\tau=8$, this limits $a$ to \num{1400} cells.

\subsection{Skewed tiling}\label{sec:design-skew}

Skewed tiling (time skewing or wavefront blocking) computes almost every cell update once (\cref{fig:concept}c).
Time skewing is classical for stencils in cache~\cite{wellein2009efficient,malas2015multicore,bandishti2012tiling,frigo2005cache,tang2011pochoir} and has been applied to data on the CPU-only local flash~\cite{midorikawa2016blktune}, whereas we apply it to blocks that a GPU streams from shared flash.
Block $b$ advances the planes $[i_0 - tR,\; i_0 + \ell - tR)$ at step $t$, where $i_0$ is its first interior plane.
The right edge of block $b$ recedes by $R$ each step, so it needs no data from block $b+1$.
The $2R$ planes to its left at level $t-1$ are those that block $b-1$ computed last at that level.
Block $b-1$ keeps them in a \textit{halo buffer} of $\tau+1$ slots with $2R$ planes each \supp{supp:impl-design}.
The halo buffer is written and read by the same rank, so it adds no halo exchange.

Block~0 closes the periodic direction by recomputing its left edge as in overlapped tiling.
A block reads its interior at level~0 and writes a band at level $\tau$, shifted left by $R\,\tau$, so that the written ranges tile the domain.
The working set holds $\ell + (\tau+2)R$ planes and the halo buffer and thus fits a larger $\tau$ than overlapped tiling.

The I/O traffic is
\begin{equation}
  q_\mathrm{sk} = 2\beta / \tau
  \label{eq:traffic-skew}
\end{equation}
bytes per cell update.
A time tile computes $\tau n_z + R\,\tau(\tau-1)/2$ plane updates, whereas the in-core mode computes $\tau n_z$.
For $5.4\times$ oversubscription and $\tau = 64$, the extra work is \SI{1.1}{\percent}.

\subsection{Streaming pipeline}\label{sec:design-io}

While the GPU advances block $b$, a writer stores block $b-1$ and a reader loads block $b+1$ (\cref{fig:concept}b).
The reader and the writer each own staging buffers and a pool of host threads, where each thread issues an \texttt{O\_DIRECT} \texttt{pread} or \texttt{pwrite}.
The buffers are rotated by pointer at the end of a time tile.
A run \textit{stalls} when computation cannot hide I/O.

Skewed tiling writes planes already read, so its reader and writer do not cause a data race.
For fp32 storage and no fused multiply--add contraction, the streamed cases bitwise reproduce the in-core case \supp{supp:exact}.

\subsection{APU memory}\label{sec:design-apu}

The solver keeps its buffers in \texttt{hipMalloc} memory on the device (a step is 17 times slower when staging in managed memory, see \supp{supp:impl-design}).
A block computes on a \textit{slab} of $k_p$ planes in device memory.
An explicit copy in each direction moves the slab once per time tile at \SI{1}{\percent} of the step cost, and \texttt{O\_DIRECT} uses pinned host buffers.
The GPU executes at a fraction of its peak rate when its allocation exceeds the free \SI{2}{\mebi\byte} \textit{huge pages} of the compute node.
Here, we set the max working set to the fewest free huge pages of all job nodes \supp{supp:pages}.

\section{Cost model}\label{sec:model}

The cost model predicts the time of a tile sweep, so that $\tau$ and the number of nodes per Rabbit can be chosen before a run.
Its inputs are separate measurements of the hardware, solver, and geometry of the solver's blocks; there are no fit constants.

\subsection{Model components}\label{sec:model-comp}

\begin{figure}[t]
  \includegraphics{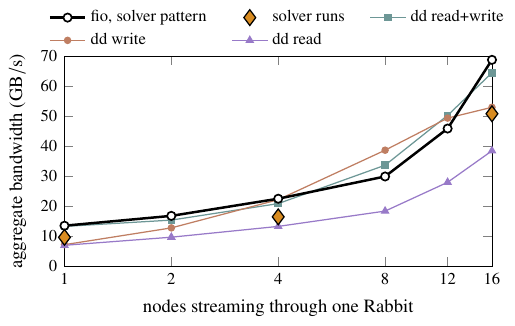}
  \caption{
      Aggregate bandwidth of one Rabbit against the number of nodes streaming through it.
      The lines are \texttt{dd} streams and the solver's I/O pattern measured with \texttt{fio}.
      The \texttt{fio} line is the model's flash component (\cref{sec:model-comp}).
      Diamonds mark the I/O bandwidth of solver runs.
  }
  \label{fig:rabbit}
\end{figure}

\Cref{tab:components} lists the components.
The kernel time per plane update and the halo exchange cost are measured via the in-core mode on domains of 64--\num{2048}~planes per rank.
Every rank on 8~nodes has neighbors on other nodes in both directions, so larger runs use the 8-node exchange cost.
The flash component $S_{rw}(m)$ is the bandwidth of one Rabbit for the solver's I/O pattern with $m$ of its nodes active and no outside contention.
It is measured with \texttt{fio} and no solver on a dedicated chassis for $m=1,2,4,8,12,16$, interpolated linearly in between (\cref{fig:rabbit}).

\begin{table}[t]
  \caption{Independent measurements of the cost model components, per rank, for a $512\times512$ cross-section (\cref{sec:model-comp}).}
  \label{tab:components}
  \begin{tabular}{@{}lr@{}}
  \toprule
  component & value \\
  \midrule
  kernels, per plane per step & \SI{79.5}{\micro\second} \\
  exchange, per call & \SI{0.71}{\milli\second} \\
  exchange per plane, 1 / 2--4 / 8 nodes & 12.6 / 21 / \SI{32}{\micro\second} \\
  copy to and from the GPU & \SI{880}{\giga\byte\per\second} \\
  GPU codec, fixed rate / rate-allocated: encode & 690 / \SI{182}{\giga\byte\per\second} \\
  \quad decode & 426 / \SI{413}{\giga\byte\per\second} \\
  Rabbit, one node: read / write & 7.2 / \SI{7.3}{\giga\byte\per\second} \\
  Rabbit, both at once, per node & \\
  \quad $m=1$ / 2 / 4 & 13.5 / 8.4 / \SI{5.6}{\giga\byte\per\second} \\
  \quad $m=8$ / 12 / 16 & 3.7 / 3.8 / \SI{4.3}{\giga\byte\per\second} \\
  \bottomrule
  \end{tabular}
\end{table}

The computation of block $b$ takes
\begin{equation}
  \begin{split}
  C_b ={}& \sum_{t} w_{bt}\,\kappa(w_{bt}) + \tau\,e_0 + e_1 \sum_{t}(w_{bt}+2R) \\
         & + \frac{2\,k_p\,p\,\beta_s}{B_c} + \ell\,p\,\beta_f \Bigl(\frac{1}{B_e} + \frac{1}{B_d}\Bigr),
  \end{split}
  \label{eq:cb}
\end{equation}
where $w_{bt}$ is the band of planes that step $t$ computes and $\kappa$ is the kernel time per plane update.
Here, $e_0$ and $e_1$ are the exchange costs per call and plane.
The slab has $k_p$ planes of $p$ cells and $\beta_s$ bytes per cell, copied at bandwidth $B_c$.
The last term applies only to compressed storage, where $\beta_f$ is the fp32 bytes of the stored fields per cell and $B_e$ and $B_d$ are the encode and decode rates on the GPU.
The band sizes follow the loop bounds of \cref{sec:design} \supp{supp:impl-model}.

Each of the node's 4~ranks reads $r$ block planes and writes $\ell$, where $r = \ell$ in skewed tiling and $r = \ell + 2R\,\tau$ in overlapped tiling.
Reads and writes share the bandwidth $S_{rw}(m)$ during simulation.
For overlapped tiling, a block reads more planes than it writes, and the extra reads run at full read bandwidth $S_r(m)$.
The I/O time of a block follows as
\begin{equation}
  I = \frac{8\,\ell\,p\,\beta}{S_{rw}(m)/m} + \frac{4\,(r - \ell)\,p\,\beta}{S_r(m)/m},
  \label{eq:ib}
\end{equation}
where $\beta$ is the stored bytes per cell.
Since the reader and the writer run concurrently with computation, a tile sweep of $N = \lceil n_z/\ell \rceil$ blocks takes
\begin{equation}
  \begin{split}
    T = {}& \sum_b C_b + (N - 2)\max(0,\, I - \bar{C}) \\
          & + \max(0,\, I_r - \bar{C}) + \max(0,\, I_w - \bar{C}) + F + D,
  \end{split}
  \label{eq:sweep}
\end{equation}
where $\bar{C} = \mathrm{mean}(C_b)$ and $N\ge2$.

The reader and writer run one block ahead and behind of the computation.
Thus, the first block's computation overlaps the read of the second block and takes $I_r = 4\,r\,p\,\beta/(S_r(m)/m)$.
Similarly, the last block's computation overlaps the write of prior block and takes $I_w = 4\,\ell\,p\,\beta/(S_w(m)/m)$.

The I/O adds cost when it takes longer than the block computation, though no computation hides the very first read $F$ or the last write $D$.
These run at the bandwidths $S_r(m)$ and $S_w(m)$, also measured with \texttt{fio}, so that
\begin{equation}
  F = \frac{4\,(r + h)\,p\,\beta}{S_r(m)/m}, \qquad D = \frac{4\,(\ell + h)\,p\,\beta}{S_w(m)/m},
  \label{eq:fill}
\end{equation}
where $h$ is the $R\,\tau$ planes of the wavefront in skewed tiling and 0 in overlapped tiling.

\subsection{Blocking factor and Rabbit nodes}\label{sec:model-m}

For a block away from the ends of a skewed tile sweep, $C_b$ is nearly proportional to the cells it advances at a rate $r_c$ per node.
Similarly, $I$ is nearly proportional to the moved $2\beta$ bytes per cell per time tile.
Thus, the computation hides I/O when
\begin{equation}
  \tau \ge \frac{2\,\beta\,r_c}{S_{rw}(m)/m} .
  \label{eq:hide}
\end{equation}
This condition matches that of \citet{wonnacott2000using} for time skewing to keep a processor busy.
Here, several nodes share one flash device and the bandwidth per node decreases from \SI{13.5}{\giga\byte\per\second} for one node to \SI{4.3}{\giga\byte\per\second} for 16 (\cref{tab:components}).

\begin{figure}[t]
  \includegraphics{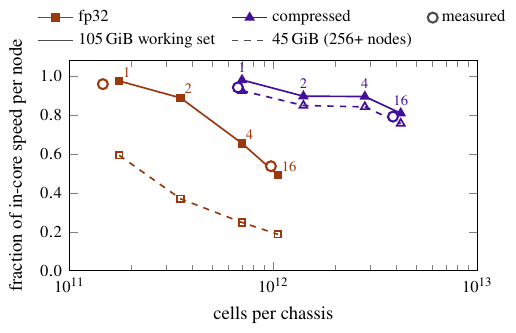}
  \caption{Capacity against speed per node for one chassis with $m$ of its nodes on its Rabbit (labels), from the cost model.
    The working set per APU is \SI{105}{\gibi\byte} (solid) or \SI{45}{\gibi\byte} (dashed).
    Circles are measurements for one node and for a full chassis (\cref{sec:model-m}).}
  \label{fig:capacity}
\end{figure}

The condition of \cref{eq:hide} determines how many nodes can share a Rabbit.
For fp32 storage, $\beta=\SI{24}{\byte}$ and $r_c\approx\SI{11}{\giga\cell\per\second}$.
For $\tau=64$, a node needs \SI{8.3}{\giga\byte\per\second}, so the computation hides the I/O with only one or two nodes per Rabbit.
For compressed storage at 8~bits per value, $\beta=\SI{6}{\byte}$ and a node needs \SI{2.1}{\giga\byte\per\second}, so all 16~nodes of a chassis can share a Rabbit.
A node holds $\min(\SI{4}{\tebi\byte},\,\SI{24}{\tebi\byte}/m)$, so a chassis holds more cells with each added node until it has 6.
The speed of each node is set by \cref{eq:hide} (\cref{fig:capacity}).
Thus, sharing a Rabbit lowers the speed per node and raises node-hour cost, but it does not decrease throughput.

For runs on many nodes, the free huge pages limit $\tau$ through the cap on the working set of \cref{sec:design-apu}.
This cap decreases from \SI{105}{\gibi\byte} on one node to about \SI{45}{\gibi\byte} for $\ge$256~nodes \supp{supp:pages}.
In this case, this limits a rank with a $512\times512$ cross-section to $\tau = 24$.

\subsection{Validation}\label{sec:model-valid}

\begin{figure}[t]
  \includegraphics{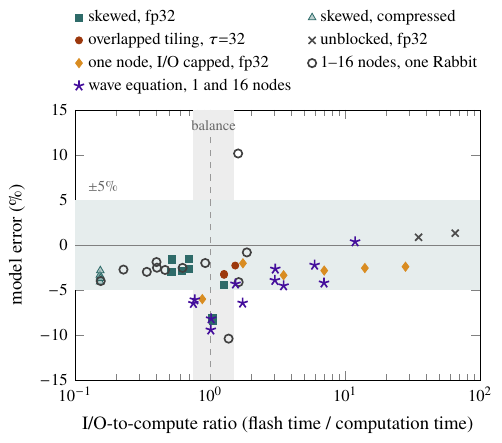}
  \caption{Error of the cost model against the I/O-to-compute ratio of each measured run.
    The error is the modeled time of a tile sweep less the measured time, divided by the measured time.
    The band marks $\pm\SI{5}{\percent}$, and the gray strip marks ratios of 0.75--1.5 (\cref{sec:model-valid}).}
  \label{fig:modelval}
\end{figure}

The model predicts most runs at $\tau = 32$--64 away from the balance of computation and I/O to within \SI{5}{\percent}.
Compressed storage at up to $100\times$ oversubscription is also within this range.
\Cref{fig:modelval} shows the error using the full working set, including 1--16~nodes per Rabbit \supp{supp:modelval}.
The error is plotted against the I/O-to-compute ratio, which is the modeled I/O time of a block divided by its computation time.
A ratio above 1 means an I/O-bound run, and a ratio near 1 marks the balance point.

The only exception to this trend is a full chassis in fp32 filled to \SI{1.45}{\tera\byte} per node (\cref{fig:capacity}), though for this case the ratio is 1.6 and the run is \SI{10}{\percent} faster than the model.

For the compressed runs of \cref{sec:eval-scale}, the model is within \SI{4}{\percent} on 64--256~nodes and \SIrange{6}{10}{\percent} low on 1--32~nodes (\cref{fig:scaling}).
These runs use the working set capped as at scale, and the computation hides the I/O at $\tau = 24$.

For one-node runs near the balance point, with ratios of 0.75--1.5, the model is \SIrange{5}{8}{\percent} low.
This is because I/O that overlaps computation runs \SI{7}{\percent} slower than I/O alone on a single node \supp{supp:impl-model}.
For fp32 storage on 4~nodes in weak scaling, the model is \SI{10.4}{\percent} low \supp{supp:impl-model}.

The model and design also apply to other stencil-like codes, here verified for a 3D acoustic wave solver.
The solver advances a leapfrog scheme with a linear 8th-order Laplacian stencil of halo width 4 and stores 3~fields in \SI{12}{\byte} per cell in fp32.
The wave solver runs through the same pipeline and reproduces in-core runs at $\tau = 1$--256.
We instrument this case on one node at $5.4\times$ and $21.8\times$ oversubscription and $\tau = 16$--256, and on a full chassis at $\tau = 64$--256.
The model predicts each run within \SI{10}{\percent} and underpredicts for $\tau > 16$ (\cref{fig:modelval}).
For $\tau = 64$, the solver is I/O-bound and runs at 0.29 of its in-core speed, whereas it runs at 0.86--0.91 for $\tau = 256$.
\Cref{eq:hide} predicts that the stall vanishes at $\tau = 190$ and our measurements show the stall vanishing between $\tau = 192$ and 256.

\section{Evaluation}\label{sec:eval}

\subsection{Configuration}\label{sec:eval-setup}

We simulate an inviscid set of vortices in fp32 at a fixed time step size.
Each rank holds a pencil of $512\times512\times n_z$ cells that is long in $z$.
Unless stated otherwise, we store the state in fp32 and time a tile sweep after laying the state out on flash.
We report each streamed rate as a fraction of the in-core rate of the same code at the same cross-section size, which is \SI{11.3}{\giga\cell\per\second} per node and \SI{0.35}{\nano\second} per cell update on one MI300A APU.
The \SI{10.5}{\tera\flop\per\second} of the in-core kernels is \SI{41}{\percent} of the roofline at their arithmetic intensity of 4.8 \supp{supp:roofline}.

\subsection{One node}\label{sec:eval-node}

\begin{figure}[t]
  \includegraphics{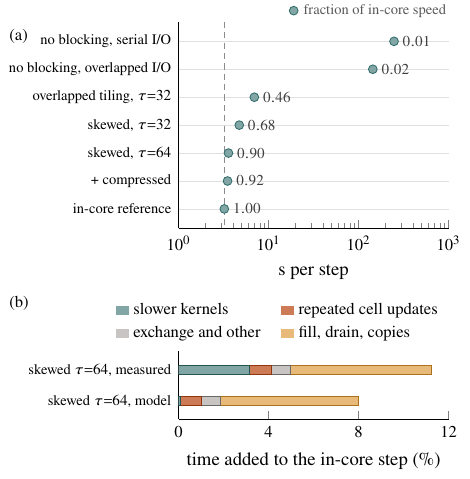}
  \caption{One node at $5.4\times$ oversubscription.
    (a) Ablation: time per step as each technique is added, with the fraction of in-core speed.
    (b) Time that skewed tiling at $\tau = 64$ adds to the in-core step, by part, measured and from the cost model (\cref{sec:eval-node,sec:model}).}
  \label{fig:ablation}
\end{figure}

For a step streamed from flash, skewed tiling gives 0.90 of in-core speed and a speedup of 40 over streaming without blocking.
\Cref{fig:ablation} shows the time per step as the techniques of \cref{sec:design} are added one at a time on one node at $5.4\times$ oversubscription.
For streaming without temporal blocking, a step takes \SI{144}{\second} even with the reads and writes overlapped, whereas a step in HBM takes \SI{3.2}{\second}.
Skewed tiling at $\tau = 64$, which overlapped tiling cannot fit in this working set, takes \SI{3.6}{\second}.
Compressed storage at 8~bits per value runs at 0.92.
The remaining gap to in-core speed comes from filling and draining the pipeline and from slower kernels, not from waiting on I/O.
Skewed tiling at $\tau = 64$ adds \SI{11}{\percent} to the in-core time (\cref{fig:ablation}b), of which the first read and the last write account for \SI{5.7}{\percent} and the slower kernels for \SI{4.1}{\percent}.

\begin{figure}[t]
  \includegraphics{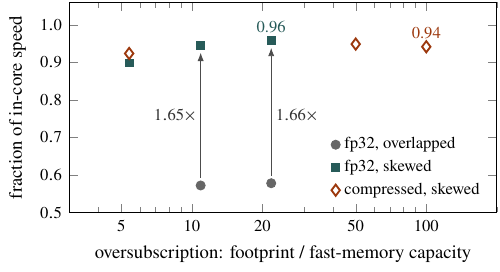}
  \caption{Fraction of in-core speed against oversubscription on one node (\cref{sec:eval-node}).
    Arrows join overlapped tiling to skewed tiling at the same oversubscription.}
  \label{fig:loading}
\end{figure}

One node holds 21.8 times its in-core capacity at 0.96 of in-core speed, and 100 times with compressed storage at 0.94.
\Cref{fig:loading} shows the fraction of in-core speed against oversubscription on one node.
For $10.9\times$ and $21.8\times$ oversubscription, skewed tiling at $\tau = 64$ runs without a stall at 0.95 and 0.96, respectively.
The larger case is \num{1.46e11} cells and \SI{3.2}{\tebi\byte} of fp32 state on one node.
Compressed storage at 8~bits per value with the rate allocated (\cref{sec:compression}) lets one node hold \num{3.4e11} cells at $50\times$ oversubscription and \num{6.7e11} at $100\times$.
These runs store \SI{1.8}{\tebi\byte} and \SI{3.7}{\tebi\byte} on the Rabbit and run without waiting on I/O at 0.95 and 0.94 of in-core speed, respectively.

\subsection{Sixteen nodes on one Rabbit}\label{sec:eval-rabbit}

\begin{figure}[t]
  \includegraphics{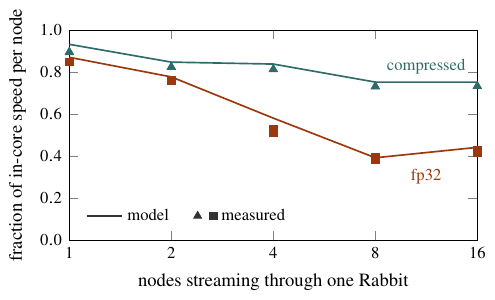}
  \caption{Weak scaling on one Rabbit, $512\times512\times\num{17408}$ cells per rank, $\tau = 64$ (\cref{sec:eval-rabbit}).}
  \label{fig:weak}
\end{figure}

For all 16~nodes on one Rabbit, fp32 storage loses half its speed, but compressed storage keeps 0.73 of in-core speed.
\Cref{fig:weak} shows weak scaling on one Rabbit, from 1 to 16~nodes of one chassis at $\tau = 64$ with $512\times512\times\num{17408}$ cells per rank.
For fp32 storage, the fraction of in-core speed decreases from 0.85 on one node to 0.42 with all 16 since the flash bandwidth per node decreases.
However, compressed storage moves a quarter of the bytes and remains at 0.73 without a stall for 8 and 16~nodes.
Thus, a full chassis runs compressed state at 1.8 times the rate of fp32 state.
Compressed storage is compute-bound at every node count and is slowed only by the exchange between nodes, which slows the in-core mode by as much.
The model includes the off-node exchange cost and is within \SI{5}{\percent} of each point except fp32 storage on 4~nodes, for which it underpredicts by \SI{10.4}{\percent}.

\subsection{Large runs and the full machine}\label{sec:eval-scale}

\begin{figure}[t]
  \includegraphics{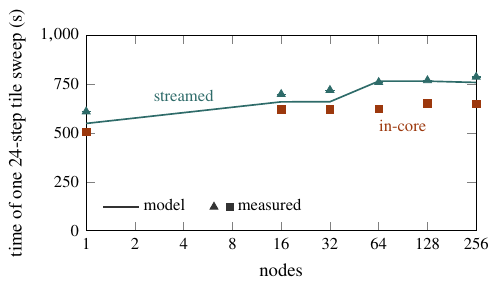}
  \caption{Compressed streaming at $\tau = 24$ compared with in-core cases at the same node count and the model at each run's most loaded Rabbit (\cref{sec:eval-scale}).
    On 256~nodes, \num{1024}~ranks of $512\times512\times\num{230000}$ cells use 51 Rabbits, and the free huge pages limit the working set to \SI{45.6}{\gibi\byte}.}
  \label{fig:scaling}
\end{figure}

From 1 to 256~nodes, compressed storage runs at 0.82--0.89 of in-core speed at the same node count, and on 256~nodes it holds \num{6.2e13} cells.
\Cref{fig:scaling} compares each run with the in-core mode at the same node count.
For 256~nodes, the state takes \SI{1.45}{\tera\byte} per node, and the run holds 36 times the cells that its HBM holds in the in-core mode.
The largest published simulation on El~Capitan held \num{1.13e14} cells in fp16 on \num{10750}~nodes~\cite{wilfong2025simulating}, and the 256-node run holds 23 times as many cells per node.
The free huge pages limit $\tau$ to 24 (\cref{sec:model-m}).
For one node and for 256~nodes, a tile sweep takes \SI{611}{\second} and \SI{788}{\second}.
This \SI{29}{\percent} slowdown matches that of the in-core mode since both modes incur the same exchange.
In fp32, the same \SI{1.45}{\tera\byte} per node holds a quarter of the cells, and the run is I/O-bound.
A tile sweep takes \SIrange{832}{874}{\second} at 0.19 of in-core speed, whereas the model predicts \SI{780}{\second}.
Thus, compressed storage holds 4 times as many cells as fp32 storage and runs 4.3 times as fast.

We also apply the method to a resolved fluid flow simulation.
The viscous and heat-conduction terms of the Navier--Stokes equations are added at second order within the existing halo exchange.
Decaying compressible turbulence is simulated on $\num{16384}\times\num{16384}\times\num{34816}$ cells (\num{9.3e12}) with 256~nodes, compressed storage, and $\tau = 24$.
The run holds 5.4 times the cells that the HBM of its nodes holds in the in-core mode, and so would require more nodes than all of Tuolumne (1100 against 1383 required) for in-core computation.
For an initial turbulent Mach number of 0.4, the Taylor-scale Reynolds number at the peak of the dissipation is 118 and the grid resolves the Kolmogorov length $\eta$ to $k_\mathrm{max}\eta = 1.74$.
The run executes \num{7680}~steps in \SI{15.2}{\hour}.
For 64 and 256~nodes with the same rank size, a tile sweep takes \SI{160}{\second} and \SI{162}{\second}, respectively.
Compressed storage changes the kinetic energy and the dissipation by less than \num{2e-5} relative to fp32 storage.

For El~Capitan, the cost model predicts that compressed storage on its 704~Rabbits holds \num{3.0e15} cells at 0.76 of in-core speed, about \SI{31}{\second} per step \supp{supp:projection}.
This is about 27 times the 113 trillion grid points of the largest published CFD simulation on the same machine~\cite{wilfong2025simulating} and 40 times the in-core capacity of its HBM.
The speed is a projection, though the model is within \SI{4}{\percent} of the measured compressed runs on 64--256~nodes (\cref{sec:model-valid}).

The parallel file system of Tuolumne, Lustre on hard drives, is not a drop-in replacement for near-node flash \supp{supp:lustre}.
For one node at $5.4\times$ oversubscription, fp32 storage runs at 0.33 of in-core speed from Lustre and 0.90 from the Rabbit.
Every added chassis adds its own Rabbit, whereas the share of Lustre for each node decreases as the inverse of the node count.

\subsection{Node-local flash}\label{sec:eval-second}

The design and the cost model also apply to a node with discrete GPUs and node-local flash.
An example compute node instrumented here has 8~AMD MI350X GPUs, and the reads and writes of 8~ranks share one local NVMe drive \supp{supp:second}.
Each MI350X computes about 1.6 times as fast as the MI300A and the drive moves \SI{6.44}{\giga\byte\per\second} of concurrent reads and writes.
Thus, the node has about \SI{14}{\percent} of the flash bandwidth per unit of computation of an El~Capitan-class node alone on its Rabbit, so \cref{eq:hide} suggests a larger $\tau$ or fewer stored bytes.
For fp32 storage at $\tau = 64$, a tile sweep runs at 0.26 of in-core speed (\cref{tab:second}).
For fp16 storage, which halves the stored bytes, and $\tau = 144$, it runs at 0.63, and at 0.85 for \num{81920} planes per rank, for which filling and draining the pipeline take a smaller share of the sweep.
The cost model uses components measured on the node and is within \SI{8}{\percent} of each run.
It does not include the \SI{10.5}{\percent} slowdown of the kernels beside concurrent I/O on this node, so the two compute-bound runs are \SIrange{4}{7}{\percent} slower than predicted.

\begin{table}[t]
  \setlength{\tabcolsep}{4pt}
  \caption{Tile sweeps on one node of 8~MI350X GPUs with a $512\times512$ cross-section (\cref{sec:eval-second}).
  The measured time is the mean of two runs, and the model uses the components of this node; two further runs are in the supplement.
  Times are in seconds.}
  \label{tab:second}
  \begin{tabular}{@{}lrrrrrr@{}}
  \toprule
  storage & $\tau$ & planes & measured & model & error & fraction \\
  \midrule
  fp32 & 64  & \num{8192}  & 118.3 & 124.5 & \SI{+5.2}{\percent} & 0.26 \\
  fp16 & 144 & \num{8192}  & 109.2 & 104.5 & \SI{-4.3}{\percent} & 0.63 \\
  fp16 & 144 & \num{81920} & 805.3 & 747.0 & \SI{-7.2}{\percent} & 0.85 \\
  \bottomrule
  \end{tabular}
\end{table}

\section{Storage precision on smooth and shocked flows}\label{sec:compression}

Storage in fp16 or compressed form holds more cells but adds error to the stored state.
Temporal blocking determines how often the state is rounded to its storage format.

\subsection{Rounding once per time tile}\label{sec:prec-trip}

Rounding the stored state once per time tile, not once per step, reduces the error of fp16 storage by two orders of magnitude.
Under round-to-nearest, rounding error grows with the number of roundings~\cite{croci2022effects,klower2022fluid}, and codes that store their state in 16~bits round it at least once per step~\cite{lehmann2022accuracy,wilfong2025simulating}.
\Citet{laney2013assessing} found that compressing the whole state of a simulation at every cycle can break it, whereas compressing it at the frequency of checkpoints does not.
Temporal blocking sets this frequency without extra work.

The state is kept in fp32 for the $\tau$ steps of a time tile and rounded once at write-back, so over $n_t$ steps it is rounded $n_t/\tau$ times.
A chaotic flow amplifies any perturbation, so a pointwise difference from the fp64 reference does not isolate the error from storage.
Thus, we compare statistics with an fp64 reference and state each difference as a multiple of the fp32 error.
We run an \textit{ensemble} of 5~members with uncompressed fp32 storage and Mach numbers perturbed by a few units in the last place.
The fp32 error is the largest difference from the reference in this ensemble, so a format at $1\times$ is as close to the reference as fp32 itself.

\begin{figure}[t]
  \includegraphics{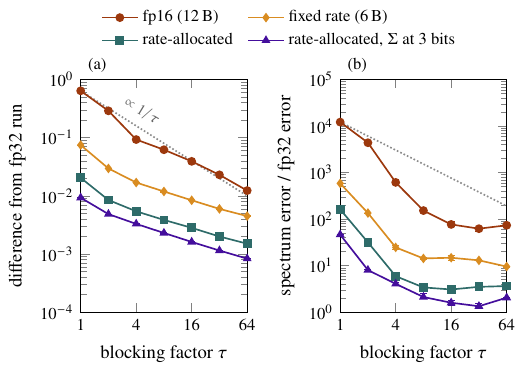}
  \caption{Error of the stored state against the temporal blocking factor $\tau$, median and range of 5~members (\cref{sec:prec-trip}).
    (a) Relative $L_2$ difference from the uncompressed fp32 run.
    (b) Spectrum difference from the fp64 reference, in multiples of the fp32 error.
    Dotted: proportional to $1/\tau$.
    The spread across members is below \SI{3}{\percent}.
  }
  \label{fig:tripdepth}
\end{figure}

We also compare the state itself with the run from the same initial state with uncompressed fp32 storage.
A lossless format would reproduce this run, so the difference measures only the error from storage.
\Cref{fig:tripdepth} shows the inviscid Taylor--Green vortex at Mach 1 and $t=9.6$ for each of the 5~members.
The domain of $128\times128\times2048$ cells holds 16 periodic copies of the $2\pi$ cube, so that $\tau$ can be 64.
For every format, the difference from the uncompressed run is smaller for larger $\tau$.
For fp16 storage, it decreases from 0.64 in relative $L_2$ at $\tau=1$ to 0.012 at $\tau=64$, and for compressed storage it decreases by a factor of 11--17.

For rounding once per step and once every 16~steps, the spectrum of fp16 storage differs from the fp64 reference by $\num{12200}\times$ and $77\times$ the fp32 error, respectively.
This improvement of $159\times$ exceeds the 16-fold reduction in roundings.

\begin{table}[t]
  \caption{Difference of the blast waves from an fp64 reference with the state rounded to its storage format at every step or once every 16~steps (\cref{sec:prec-rd}).
    The Taylor--Green vortex and further formats are in \suppref{supp:precision}.}
  \label{tab:precision}
  \setlength{\tabcolsep}{3.5pt}
  \begin{tabular}{@{}llrrrr@{}}
  \toprule
  storage & rounded & \si{\byte}/cell & $L_1(\rho)$ & $L_1(p)$ & energy \\
  \midrule
  fp32 (baseline) & -- & 24 & \num{9.7e-4} & \num{8.3e-4} & \num{1e-4} \\
  fp16 & every step & 12 & \num{1.1} & \num{1.3} & \num{2e-1} \\
  fp16 & every 16 steps & 12 & \num{5.9e-3} & \num{3.3e-3} & \num{3e-4} \\
  fixed rate & every step & 6 & \num{1.1e-2} & \num{9.6e-3} & \num{1e-4} \\
  fixed rate & every 16 steps & 6 & \num{2.5e-3} & \num{2.0e-3} & \num{1e-4} \\
  rate-allocated & every step & 6 & \num{2.1e-3} & \num{1.9e-3} & \num{1e-4} \\
  rate-allocated & every 16 steps & 6 & \num{9.7e-4} & \num{8.3e-4} & \num{1e-4} \\
  \bottomrule
  \end{tabular}
\end{table}

\subsection{Allocating fixed-rate slots}\label{sec:prec-rd}

The compressed format encodes each field of a group of 4~planes in \textit{transform blocks} of $4\times4\times4$ values with zfp~\cite{lindstrom2014fixed}.
Fixed rate stops every transform block at the same number of bits, which keeps every group in its slots but uses as many bits for a smooth transform block as for a discontinuous one (like one containing a shock wave).
The variable-rate modes avoid this, but then the size of a group is unknown in advance, and so is the size of its slot.
Each transform block is encoded one bit plane at a time, so any bit prefix is valid.
Thus, we modify the zfp encoder to keep the slots and reallocate bits within each group.
Each transform block takes one of 12 rates from 0 to 16~bits per value, such that the group fills exactly the bytes of 8~bits per value.
This choice of rates is the Lagrangian allocation of a bit budget~\cite{everett1963generalized,shoham1988efficient}, which JPEG2000 applies to embedded block codes~\cite{taubman2000high}.

The encoder chooses one threshold so that the group fills its bytes.
A transform block moves up one rate at a time while the error saved per added bit, its \textit{slope}, exceeds this threshold.
Since zfp spends its bits deterministically, one transform and bit count per bit plane give the truncation rate and an error estimate with no trial encoding~\cite{auli2009distortion} \supp{supp:rd}.

$\Sigma$ is an initial guess for the next Jacobi solve and is stored in 3~bits, which leaves each cell with an average of 9~bits per value for each flow field in the same \SI{6}{\byte}.
The decoder corrects the truncation bias~\cite{fox2024enhancing}.
For one node at $5.4\times$ oversubscription, a tile sweep takes \SI{223.3}{\second} and \SI{222.8}{\second} with the rate-allocated and fixed-rate codecs, respectively.

For every $\tau$, allocating the bits gives 3--4 times less error than fixed rate, and the allocation with $\Sigma$ at 3~bits gives 5--8 times less (\cref{fig:tripdepth}a).
For $\tau = 16$ and fixed rate, the spectrum differs from the fp64 reference by 15 times the fp32 error.
Allocating the rate reduces this to 3.1 times, and storing $\Sigma$ at 3~bits reduces it further to 1.6 times.
For rounding at every step, this format differs from the reference by 46 times the fp32 error.

\begin{figure}[t]
  \includegraphics{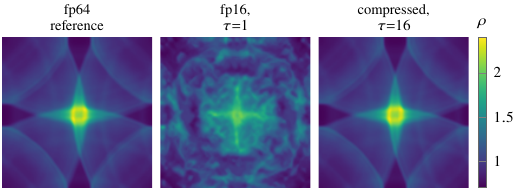}
  \caption{
    Density in a plane through one blast at $t=4.1$.
    (left to right) fp64 reference, fp16 rounded each step, and 8-bit compressed rate allocated, rounded once per time tile of $\tau = 16$ (\cref{sec:compression}).
  }
  \label{fig:blast}
\end{figure}

For a flow with shock waves, compressed storage with the rate allocated matches fp32, whereas fp16 storage rounded at every step does not.
Shocks are a more challenging test, as error at the field discontinuity moves the shock.
To stress this mechanism, we place one spherical blast at 30 times the ambient pressure in each $2\pi$ cube of a periodic $128\times128\times512$ domain.
We run it to $t=4.1$, which is after the neighboring blasts have collided (\cref{fig:blast}).
The fp32 runs differ from an fp64 reference by less than \num{1e-3}, so we compare density and pressure pointwise.
Their $L_1$ difference is normalized by the variation of the reference, and the total energy is compared by its time drift (\cref{tab:precision}).
For fp16 storage rounded at every step, the flow is not reproduced and the total energy drifts by \SI{20}{\percent}.
However, fp16 storage rounded once per time tile differs from the reference by $6\times$ the fp32 error.
The rate-allocated codec at 8~bits per value and one rounding per time tile matches the fp32 results.

\section{Limitations}\label{sec:limitations}

The size of the working set limits the rank cross-section at large $\tau$.
As a result, the domain shape and decomposition depend on it, though this could be relaxed by tiling the cross-section.
Schemes with an implicit solve fall outside the method as presented and require further communication treatment.

A Rabbit allocation lasts one job, so a longer simulation must copy its state to the Lustre file system and back.
At the \SI{14}{\giga\byte\per\second} that 16~nodes write to Lustre, this copy takes \SI{1.2}{\hour} for \num{1e13} cells in compressed storage.
The allocation stripes data over the drives without redundancy, and every tile sweep writes the whole state.

\section{Related work}\label{sec:connections}

\textit{Out-of-core stencils.}
\Citet{leiserson1997efficient} first advanced a relaxation several steps per sweep over out-of-core data.
GPU codes that stream from host DRAM with temporal blocking handle 3--10 times the device memory at \SIrange{80}{95}{\percent} of in-core speed~\cite{endo2015realizing,shimokawabe2017stencil,reguly2017beyond,miki2019pacc,shen2025synergy,perepelkina2021extending}.
Compressing the transfers doubles the usable temporal blocking factor~\cite{shen2023compression}.
In addition to the flash results of \cref{sec:intro}, spectral DNS streams its state without temporal blocking through SSD~\cite{yokokawa2023io}.
These implementations use private or host memory, whereas we stream a nonlinear high-order solver from flash shared by many allocated APUs.

\textit{Near-node flash and GPU storage.}
Near-node flash has served as a burst buffer and checkpoint tier~\cite{liu2012role,henseler2016architecture,moody2010design}.
The only application study of Rabbits used them for checkpoints and output~\cite{lumsden2025optimizing}.
DRAGON, BaM, and ZeRO-Infinity can page or stream GPU data from NVMe~\cite{markthub2018dragon,qureshi2023gpu,rajbhandari2021zeroinfinity}.

\textit{Compressed and low-precision state.}
Fixed-rate compressed arrays store simulation state in memory with loss, and their error bounds sum over the compressions~\cite{lindstrom2025zfp,fox2020stability,diffenderfer2019error}.
A 16-bit state loses the small increments of each step~\cite{croci2022effects,klower2022fluid}.
Compensated summation can recover precision~\cite{klower2022fluid}, and mixed-precision solvers can avoid truncation by accumulating state in fp32~\cite{siklosi2025reduced,lehmann2022accuracy}.
\Citet{calhoun2019exploring} compress the state only at restarts.
These methods do not vary the number of roundings, which temporal blocking divides by $\tau$.
\Citet{shen2021accelerating} recompress a streamed GPU stencil state with fixed-rate zfp on every time tile.
Compression software that limits the chunk size gives each chunk the same budget~\cite{li2023sperr}, whereas \citet{hoang2019study} order bit planes across transform blocks offline by the removed error.
In contrast, our codec reallocates bits between the transform blocks of a fixed-size GPU slot.

\textit{Performance models.}
Roofline~\cite{williams2009roofline} and ECM~\cite{treibig2010introducing,stengel2015quantifying} model time as limited by computation and data transfer.
\Citet{prajapati2017simple} choose the tile size and temporal blocking factor of GPU stencils analytically.
Like \citet{kerbyson2001predictive}, we determine runtime from instrumented hardware and decomposition geometry.

\section{Conclusion}\label{sec:conclusion}

We kept the full state of a compressible flow solver on the near-node flash of El~Capitan-class systems and streamed it through HBM, where temporal blocking with skewed tiles hides the I/O behind the computation.
At \SI{96}{\percent} of its in-core speed, one node holds 21.8 times its in-core capacity (\num{1.46e11} cells).
Compressed storage on 1--256~nodes runs at \SIrange{82}{89}{\percent} of the in-core speed at the same node count.
Rounding the state only once per time tile reduces the error of fp16 storage relative to an fp64 reference by two orders of magnitude.
For every temporal blocking factor, allocating the bits of each compressed slot by rate and distortion gives 8-bit storage 3--8 times less error relative to the uncompressed state than fixed rate.
A cost model built only from measured parts predicts the time of a tile sweep on the GPU to within \SI{11}{\percent} for 1--256~nodes.
A viscous turbulence simulation of \num{9.3e12} cells ran on 256~nodes at 5.4 times their in-core capacity.
The cost model projects that compressed storage on all of El~Capitan holds \num{3.0e15} (3 quadrillion) cells at \SI{76}{\percent} of in-core speed.
The design and the cost model also apply to a node with 8~discrete GPUs and a node-local NVMe drive, for which fp16 storage executes at \SI{85}{\percent} of in-core speed.
The cost model predicts that compressed streaming of \numrange{1e12}{1e13} cells takes 1.1 times the node-hours of an in-core run of the same cells.

\section*{Code availability}

The solver, the cost model, and scripts for the runs are available at \url{https://github.com/sbryngelson/streaming-pde} under the Apache License 2.0.

\section*{Acknowledgments}

This work was supported by the U.S.\ Department of Energy, National Nuclear Security Administration, under the Predictive Science Academic Alliance Program (PSAAP-IV) through the Center for Information Geometric Mechanics and Optimization (CIGMO, Award DE-NA0004261) and the Center for Multiscale Modeling of Multiphase Combustion (CM3C, Award DE-NA0004263).
Computations used the Tuolumne supercomputer at Lawrence Livermore National Laboratory's Livermore Computing facility.
This work was supported in part by Advanced Micro Devices, Inc. under the AMD University Program's AI \& HPC Cluster.

The author used Anthropic's Claude Code tooling to suggest prose edits, cross-check reported performance numbers against benchmarks, and review the manuscript.
The text was verified that reported values match the simulation data.
The author takes responsibility for the final manuscript.

\section*{Data availability}

All data and source code will be made available upon publication.

\bibliographystyle{IEEEtranN}
\bibliography{references}

  \appendices
  \input{supplement-body.tex}

\end{document}

%% file: preamble.tex
\usepackage[numbers,sort&compress]{natbib}
\usepackage{xurl}
\usepackage{booktabs}
\usepackage{etoolbox}
\makeatletter
\patchcmd{\@xfloat}{\@floatboxreset}{\@floatboxreset\centering}{}{\PackageWarning{preamble}{could not patch \string\@xfloat}}
\makeatother
\usepackage{amsmath}
\usepackage[T1]{fontenc}
\usepackage{newtxtext}
\usepackage{newtxmath}
\usepackage[varqu,varl,scaled=0.96]{zi4}
\usepackage{enumitem}
\usepackage[colorinlistoftodos,textsize=scriptsize]{todonotes}
\usepackage{graphicx}
\usepackage{siunitx}
\DeclareSIUnit\flop{FLOP}
\DeclareSIUnit\cell{cells}
\DeclareSIUnit\update{UP}
\DeclareSIUnit[number-unit-product = {}]\percent{\%}
\DeclareSIPrefix\micro{\ensuremath{\muup}}{-6}
\usepackage[final]{microtype}
\usepackage{longtable}
\input{colors.tex}
\usepackage{bm}
\usepackage{pgfplots}
\usepackage{pgfplotstable}
\usepgfplotslibrary{groupplots,fillbetween}
\usetikzlibrary{arrows,arrows.meta,shapes,patterns,calc,positioning,decorations.pathreplacing}
\providecommand{\SpencerAxisFont}{\small}
\providecommand{\SpencerAxisLabelFont}{\small}
\providecommand{\SpencerAxisTitleFont}{\small}
\providecommand{\SpencerTickLabelFont}{\footnotesize}
\providecommand{\SpencerLegendFont}{\footnotesize}
\providecommand{\SpencerNodeFont}{\footnotesize}
\providecommand{\SpencerAnnotationFont}{\footnotesize}
\providecommand{\SpencerPanelLabelFont}{\footnotesize}
\providecommand{\SpencerDenseLabelFont}{\scriptsize}
\input{figs/_style/pgfplots_style_template.tex}

\pgfplotsset{compat=1.18}

\usepackage{xr-hyper}
\usepackage{hyperref}
\hypersetup{
  colorlinks=true,
  linkcolor=darkrust,
  citecolor=seagreen,
  urlcolor=darkrust,
  pdfauthor={Spencer H. Bryngelson},
  pdftitle={Beyond GPU memory at in-core speed: streaming PDE solvers from near-node flash},
}
\usepackage[capitalise,noabbrev,nameinlink]{cleveref}
\crefname{equation}{}{}
\newcommand{\seccref}[3]{%
  \crefformat{#1}{##2\textcolor{seagreen}{#2~##1}##3}%
  \Crefformat{#1}{##2\textcolor{seagreen}{#2~##1}##3}%
  \crefmultiformat{#1}{##2\textcolor{seagreen}{#3~##1}##3}{ and~##2\textcolor{seagreen}{##1}##3}{, ##2\textcolor{seagreen}{##1}##3}{ and~##2\textcolor{seagreen}{##1}##3}%
  \Crefmultiformat{#1}{##2\textcolor{seagreen}{#3~##1}##3}{ and~##2\textcolor{seagreen}{##1}##3}{, ##2\textcolor{seagreen}{##1}##3}{ and~##2\textcolor{seagreen}{##1}##3}%
  \crefrangeformat{#1}{##3\textcolor{seagreen}{#3~##1}##4--##5\textcolor{seagreen}{##2}##6}%
  \Crefrangeformat{#1}{##3\textcolor{seagreen}{#3~##1}##4--##5\textcolor{seagreen}{##2}##6}%
}
\seccref{section}{Section}{Sections}
\seccref{subsection}{Section}{Sections}
\seccref{subsubsection}{Section}{Sections}
\seccref{appendix}{Appendix}{Appendices}
\seccref{subappendix}{Appendix}{Appendices}

\newcommand{\claude}[1]{\textcolor{red}{#1}}
\ifdefined\combinedbuild
  \newcommand{\suppref}[1]{\cref{#1}}
  \newcommand{\mainref}[1]{\cref{#1}}
\else\ifdefined\supplementbuild
  \newcommand{\suppref}[1]{\cref{#1}}
  \newcommand{\mainref}[1]{\cref{#1} of the paper}
  \begingroup
  \def\si#1{}\def\SI#1#2{}\def\SIrange#1#2#3{}\def\num#1{}\def\mainref#1{}\def\suppref#1{}\def\claude#1{}
  \endgroup
\else
  \newcommand{\suppref}[1]{\cref{#1}}
  \newcommand{\mainref}[1]{\cref{#1}}
  \begingroup
  \def\si#1{}\def\SI#1#2{}\def\SIrange#1#2#3{}\def\num#1{}\def\mainref#1{}\def\suppref#1{}\def\claude#1{}
  \endgroup
\fi\fi
\newcommand{\supp}[1]{(\suppref{#1})}

%% file: colors.tex
\definecolor{lightblue}{rgb}{0.63, 0.74, 0.78}
\definecolor{seagreen}{rgb}{0.18, 0.42, 0.41}
\definecolor{orange}{rgb}{0.85, 0.55, 0.13}
\definecolor{silver}{rgb}{0.69, 0.67, 0.66}
\definecolor{rust}{rgb}{0.72, 0.26, 0.06}
\definecolor{purp}{RGB}{68, 14, 156}

\colorlet{lightrust}{rust!50!white}
\colorlet{lightorange}{orange!25!white}
\colorlet{lightlightblue}{lightblue}
\colorlet{lightsilver}{silver!30!white}
\colorlet{darkorange}{orange!75!black}
\colorlet{darksilver}{silver!65!black}
\colorlet{darklightblue}{lightblue!65!black}
\colorlet{darkrust}{rust!85!black}
\colorlet{darkseagreen}{seagreen!85!black}

%% file: figs/_style/pgfplots_style_template.tex
\pgfplotsset{compat=1.18}

\providecommand{\SpencerAxisFont}{\footnotesize}
\providecommand{\SpencerAxisLabelFont}{\footnotesize}
\providecommand{\SpencerAxisTitleFont}{\footnotesize}
\providecommand{\SpencerTickLabelFont}{\scriptsize}
\providecommand{\SpencerLegendFont}{\scriptsize}
\providecommand{\SpencerNodeFont}{\footnotesize}
\providecommand{\SpencerAnnotationFont}{\scriptsize}
\providecommand{\SpencerPanelLabelFont}{\scriptsize}

\definecolor{lightblue}{rgb}{0.63,0.74,0.78}
\definecolor{steelblue}{HTML}{A1BDC7}
\definecolor{seagreen}{rgb}{0.18,0.42,0.41}
\definecolor{orange}{rgb}{0.85,0.55,0.13}
\definecolor{silver}{rgb}{0.69,0.67,0.66}
\definecolor{rust}{rgb}{0.72,0.26,0.06}
\definecolor{purp}{RGB}{68,14,156}
\definecolor{joshua}{HTML}{FBDC7F}

\colorlet{lightrust}{rust!50!white}
\colorlet{lightorange}{orange!25!white}
\colorlet{lightlightblue}{lightblue}
\colorlet{lightsilver}{silver!30!white}
\colorlet{darkorange}{orange!75!black}
\colorlet{darksilver}{silver!65!black}
\colorlet{darklightblue}{lightblue!65!black}
\colorlet{darkrust}{rust!85!black}
\colorlet{darkseagreen}{seagreen!85!black}

\pgfplotscreateplotcyclelist{spencer qualitative}{
  {darkrust,every mark/.append style={fill=darkrust,mark size=2.5pt},mark=*},
  {seagreen,every mark/.append style={fill=seagreen,mark size=2.3pt},mark=square*},
  {purp,every mark/.append style={fill=purp,mark size=2.7pt},mark=triangle*},
  {orange,every mark/.append style={fill=orange,mark size=3pt},mark=diamond*},
  {joshua,every mark/.append style={fill=joshua,mark size=3pt},mark=pentagon*},
  {lightblue,every mark/.append style={fill=lightblue,mark size=2.8pt},mark=*},
  {silver,every mark/.append style={fill=silver,mark size=3pt},mark=square*}
}

\pgfplotscreateplotcyclelist{spencer rust gradient}{
  {lightrust,every mark/.append style={fill=lightrust,mark size=2.3pt},mark=*},
  {rust!65!white,every mark/.append style={fill=rust!65!white,mark size=2.3pt},mark=square*},
  {rust,every mark/.append style={fill=rust,mark size=2.5pt},mark=triangle*},
  {darkrust,every mark/.append style={fill=darkrust,mark size=2.5pt},mark=diamond*},
  {black!80!rust,every mark/.append style={fill=black!80!rust,mark size=2.5pt},mark=pentagon*}
}
\pgfplotscreateplotcyclelist{spencer seagreen gradient}{
  {seagreen!35!white,every mark/.append style={fill=seagreen!35!white,mark size=2.3pt},mark=*},
  {seagreen!60!white,every mark/.append style={fill=seagreen!60!white,mark size=2.3pt},mark=square*},
  {seagreen,every mark/.append style={fill=seagreen,mark size=2.5pt},mark=triangle*},
  {darkseagreen,every mark/.append style={fill=darkseagreen,mark size=2.5pt},mark=diamond*},
  {black!80!seagreen,every mark/.append style={fill=black!80!seagreen,mark size=2.5pt},mark=pentagon*}
}
\pgfplotscreateplotcyclelist{spencer blue gradient}{
  {lightblue!35!white,every mark/.append style={fill=lightblue!35!white,mark size=2.3pt},mark=*},
  {lightblue!70!white,every mark/.append style={fill=lightblue!70!white,mark size=2.3pt},mark=square*},
  {lightblue,every mark/.append style={fill=lightblue,mark size=2.5pt},mark=triangle*},
  {darklightblue,every mark/.append style={fill=darklightblue,mark size=2.5pt},mark=diamond*},
  {black!80!lightblue,every mark/.append style={fill=black!80!lightblue,mark size=2.5pt},mark=pentagon*}
}

\pgfplotscreateplotcyclelist{spencer diverging}{
  {darkrust,every mark/.append style={fill=darkrust,mark size=2.5pt},mark=*},
  {orange,every mark/.append style={fill=orange,mark size=2.5pt},mark=square*},
  {silver,every mark/.append style={fill=silver,mark size=2.5pt},mark=triangle*},
  {lightblue,every mark/.append style={fill=lightblue,mark size=2.5pt},mark=diamond*},
  {seagreen,every mark/.append style={fill=seagreen,mark size=2.5pt},mark=pentagon*}
}

\pgfplotscreateplotcyclelist{spencer grayscale}{
  {black,every mark/.append style={fill=black,mark size=2.5pt},mark=*},
  {black!75,every mark/.append style={fill=black!75,mark size=2.5pt},mark=square*},
  {black!55,every mark/.append style={fill=black!55,mark size=2.5pt},mark=triangle*},
  {black!35,every mark/.append style={fill=black!35,mark size=2.5pt},mark=diamond*},
  {black!20,every mark/.append style={fill=black!20,mark size=2.5pt},mark=pentagon*}
}

\pgfplotsset{
  colormap={spencer bluewhitered}{
    color=(darklightblue)
    color=(white)
    color=(darkrust)
  },
  colormap={spencer sequential rust}{
    color=(white)
    color=(lightrust)
    color=(rust)
    color=(darkrust)
  },
}

\pgfplotsset{
  spencer axis/.style={
    scale only axis,
    width=3in,
    height=2in,
    max space between ticks=40,
    cycle list name=spencer qualitative,
    every axis/.append style={font=\SpencerAxisFont},
    every axis label/.append style={font=\SpencerAxisLabelFont},
    every axis title/.append style={font=\SpencerAxisTitleFont},
    every tick label/.append style={font=\SpencerTickLabelFont},
    tick align=inside,
    enlargelimits=false,
  },
  spencer single column/.style={
    spencer axis,
    width=3in,
    height=2in,
  },
  spencer compact panel/.style={
    spencer axis,
    width=2.2in,
    height=1.6in,
  },
  spencer small panel/.style={
    spencer axis,
    width=1.35in,
    height=1.35in,
  },
  spencer image axes/.style={
    scale only axis,
    enlargelimits=false,
    axis on top,
    major tick length=2.5pt,
    minor tick length=1.6pt,
    axis line style={draw=black!70, line width=0.35pt},
    tick style={draw=black!70, line width=0.35pt},
    minor grid style={opacity=0.1},
    major grid style={opacity=0.3},
    every axis/.append style={font=\SpencerAxisFont},
    every tick label/.append style={font=\SpencerTickLabelFont},
  },
}

\pgfplotsset{
  spencer legend/.style={
    legend cell align=left,
    draw=none,
    fill=none,
    cells={anchor=west},
    font=\SpencerLegendFont,
    /tikz/every even column/.append style={column sep=0.3cm},
  },
  spencer legend above/.style={
    legend style={
      spencer legend,
      at={(0.5,1.0)},
      anchor=south,
      legend columns=-1,
      inner sep=5pt,
    },
  },
  spencer legend below/.style={
    legend style={
      spencer legend,
      at={(axis description cs:0.5,-0.22)},
      anchor=north,
      legend columns=-1,
      inner sep=2pt,
    },
  },
  spencer legend inside ne/.style={
    legend style={
      spencer legend,
      at={(0.98,0.98)},
      anchor=north east,
      legend columns=1,
    },
  },
}

\tikzset{
  spencer mark circle/.style={mark=*,mark size=2.5pt},
  spencer mark square/.style={mark=square*,mark size=2.3pt},
  spencer mark triangle/.style={mark=triangle*,mark size=3pt},
  spencer mark diamond/.style={mark=diamond*,mark size=3pt},
  every node/.append style={font=\SpencerNodeFont},
  spencer direct label/.style={font=\SpencerAnnotationFont,inner sep=3pt},
  spencer panel label/.style={font=\SpencerPanelLabelFont,inner sep=2pt},
  spencer panel label bold/.style={font=\bfseries\SpencerPanelLabelFont,inner sep=2pt},
  spencer callout/.style={font=\SpencerAnnotationFont,inner sep=2pt},
  spencer arrow/.style={-{Latex[length=2mm]},thick,black!80},
  spencer shaded region/.style={fill=black!10,draw=none},
}

\pgfplotsset{
  reference line/.style={black,dashed,very thick,no marks},
  ideal line/.style={black!70,dashed,very thick,no marks},
  measured line/.style={thick,mark=*,mark size=2.5pt},
  measured marks/.style={only marks,thick,mark=*,mark size=2.5pt},
  baseline line/.style={black,very thick,no marks},
}

\colorlet{cFP8}{darkrust}
\colorlet{cFP32}{darkorange}
\colorlet{cBF16}{orange}
\colorlet{cFP16}{darkseagreen}
\colorlet{cFP64}{purp}
\colorlet{cBaseThomas}{black!50}
\colorlet{cBaseThomasLight}{black!90}
\colorlet{cBaseCompack}{black!50}
\colorlet{cBaseCompackLight}{black!90}
\colorlet{cBaseSparse}{black!30}
\colorlet{cTCFP8}{cFP8}
\colorlet{cTCFP16}{cFP16}
\colorlet{cTCTF32}{cBaseThomas}

\colorlet{LimiterColor}{orange}
\colorlet{IGRrTwoColor}{rust}
\colorlet{IGRrFiveColor}{seagreen}
\colorlet{ExactColor}{steelblue}
\definecolor{reflightgray}{HTML}{8C8C8C}
\definecolor{reflightblue}{HTML}{8FAFC4}
\definecolor{reflightgreen}{HTML}{A6BE8A}
\definecolor{reflightorange}{HTML}{D1A089}
\colorlet{RefOneColor}{reflightgray}
\colorlet{RefTwoColor}{reflightblue}
\colorlet{RefThreeColor}{reflightgreen}
\colorlet{RefFourColor}{reflightorange}

%% file: figs/positioning/body.tex
\begingroup
\sisetup{reset-text-series=false, text-series-to-math=true}
\colorlet{cPriorGPU}{black!70}
\colorlet{cPriorCPU}{orange}
\colorlet{cOurs}{darkseagreen}
\tikzset{
  prior label/.style={font=\SpencerDenseLabelFont, text=black!85, inner sep=4pt, align=left},
  our label/.style={font=\SpencerDenseLabelFont\bfseries, text=darkseagreen, inner sep=1.5pt, align=left},
  our label right/.style={our label, align=right},
  leader/.style={draw=black!65, line width=0.6pt, shorten <=3pt},
}
\newcommand{\figlabel}[5]{\node[#1, anchor=#4] at (axis cs:#2,#3) {#5};}
\newcommand{\figcallout}[8]{\node[#1, anchor=#6] (callout) at (axis cs:#4,#5) {#8}; \draw[leader] (axis cs:#2,#3) -- (callout.#7);}
\pgfplotsset{device patch/.style={legend image code/.code={\fill[#1] (0cm,-0.08cm) rectangle (0.3cm,0.08cm);}}}
\begin{tikzpicture}
\begin{axis}[spencer axis, width=6.5in, height=2.35in,
    xmode=log, xmin=1, xmax=100, xtickten={0,1,2},
    ymin=0, ymax=1.15, ytick={0,0.2,...,1.01},
    yticklabel style={/pgf/number format/.cd, fixed, fixed zerofill, precision=1},
    xlabel={oversubscription: footprint / fast-memory capacity},
    ylabel={fraction of in-core speed},
    legend columns=5,
    legend style={spencer legend, at={(0.5,1.0)}, anchor=south, inner sep=2pt,
                  /tikz/every even column/.append style={column sep=0.2cm}},
    clip marker paths=false,
    scatter/classes={
      hostcpu={mark=*, mark size=2.7pt, draw=white, line width=0.4pt, fill=cPriorCPU},
      hostgpu={mark=*, mark size=2.7pt, draw=white, line width=0.4pt, fill=cPriorGPU},
      hostgpulow={mark=o, mark size=1.9pt, draw=cPriorGPU, line width=0.8pt, fill=white},
      flashcpu={mark=square*, mark size=2.5pt, draw=white, line width=0.4pt, fill=cPriorCPU},
      flashcpulow={mark=square, mark size=1.75pt, draw=cPriorCPU, line width=0.8pt, fill=white},
      flashgpu={mark=square*, mark size=2.5pt, draw=white, line width=0.4pt, fill=cPriorGPU},
      flashgpulow={mark=square, mark size=1.75pt, draw=cPriorGPU, line width=0.8pt, fill=white},
      flashours={mark=square*, mark size=4.2pt, draw=white, line width=0.5pt, fill=cOurs}},
  ]
  \addlegendimage{only marks, mark=*, mark size=2.7pt, fill=black!70, draw=white}\addlegendentry{via host DRAM}
  \addlegendimage{only marks, mark=square*, mark size=2.5pt, fill=black!70, draw=white}\addlegendentry{via flash/SSD}
  \addlegendimage{device patch=cPriorGPU}\addlegendentry{prior GPU}
  \addlegendimage{device patch=cPriorCPU}\addlegendentry{prior CPU}
  \addlegendimage{only marks, mark=square*, mark size=4.2pt, fill=cOurs, draw=white}\addlegendentry{\textbf{this work}, near-node flash}
  \addplot[draw=darksilver, line width=0.6pt, fill=lightsilver, forget plot]
    table[col sep=comma, x=x, y=y] {figs/positioning/data/frontier.csv} \closedcycle;
  \addplot[ideal line, thick, forget plot, domain=1:100, samples=2] {1};
  \node[font=\SpencerDenseLabelFont\itshape, text=black!70, anchor=west, align=left, inner sep=1pt] at (axis cs:34.4,0.27)
    {no prior\\work past\\$32\times$};
  \node[font=\SpencerDenseLabelFont\itshape, text=black!70, anchor=south west, inner sep=1.5pt] at (axis cs:1,0)
    {shaded: best prior at $\ge$ this oversubscription};
  \addplot[scatter, only marks, scatter src=explicit symbolic, forget plot]
    table[col sep=comma, x=x, y=y, meta=class] {figs/positioning/data/points.csv};
  \input{figs/positioning/data/labels.tex}
  \node[our label, anchor=south west, inner sep=1pt] (lfp) at (axis cs:10.3,1.055) {fp32: 0.95--0.96 of in-core speed at 11 and 22$\times$};
  \draw[leader, draw=darkseagreen] (axis cs:10.9,0.946) -- (axis cs:10.9,1.055);  \draw[leader, draw=darkseagreen] (axis cs:21.8,0.959) -- (axis cs:21.8,1.055);
  \node[our label, anchor=north east, align=right, inner sep=1pt] (lzc) at (axis cs:100,0.765) {compressed, one node: 0.94--0.95\\at 50 and 100$\times$};
  \node[our label, anchor=north west, inner sep=1pt] (lmany) at (axis cs:34,0.6) {compressed, 256 nodes:\\0.82 at 36$\times$};
  \draw[leader, draw=darkseagreen] (axis cs:36,0.824) -- (axis cs:36,0.6);
  \draw[leader, draw=darkseagreen] (axis cs:50,0.949) -- (axis cs:50,0.765);  \draw[leader, draw=darkseagreen] (axis cs:100,0.942) -- (axis cs:88,0.765);
\end{axis}
\end{tikzpicture}
\endgroup

%% file: supplement-body.tex
\crefalias{section}{appendix}
\crefalias{subsection}{subappendix}

\section{Design and implementation}\label{supp:impl}

\subsection{Design}\label{supp:impl-design}

This section expands on \mainref{sec:design}.
About \SI{451}{\gibi\byte} of the \SI{501}{\gibi\byte} per node that \texttt{free} reports is usable and sets the in-core capacity.
Every plane occupies a fixed-size slot at a fixed offset that is aligned for \texttt{O\_DIRECT}, so any thread can read/write any plane without an index.
In skewed tiling, the level-0 edge of block $b$ is stored in the spare slot of the halo buffer.
At step $t$, the level $t-1$ planes are read from their slot and replaced by the level $t$ planes.
In overlapped tiling, the solver rejects $\ell < R\,\tau$ because the halo of a block would then read planes that an earlier block has already advanced.
For fp32 storage, builds with \texttt{-ffp-contract=off} bitwise reproduce the in-core computation.
For slabs in \texttt{hipMalloc}, managed, and coherent host memory, an fp32 step takes \SI{0.87}{\nano\second}, \SI{14.6}{\nano\second}, and \SI{130}{\nano\second} per cell update, respectively.
The blit kernels copy at \SIrange{850}{910}{\giga\byte\per\second} and take about \SI{1}{\percent} of the step.

\subsection{In-core kernel roofline}\label{supp:roofline}

We measure the fused kernels on one MI300A GPU in the in-core mode with a $512\times512\times1024$ domain.
The rocprofv3 counters over 6~steps record \num{3086} fp32 operations and \SI{641}{\byte} of HBM reads and writes per cell update.
The operations are counted from the vector add, multiply, and transcendental instructions at 64~lanes per instruction.
Each fused multiply--add is counted twice.
The fused kernels run at \SI{10.5}{\tera\flop\per\second} and \SI{2.17}{\tera\byte\per\second}.
The arithmetic intensity of the fused kernels is therefore 4.8.
The fp32 vector peak of \SI{61.3}{\tera\flop\per\second} and the HBM peak of \SI{5.3}{\tera\byte\per\second} give a ridge point of 11.6.
Thus, the kernels run at \SI{41}{\percent} of the roofline at this intensity.
The fused kernels issue vector instructions in half their cycles at 4~waves per SIMD and are thus limited by instruction latency.
\Cref{tab:roofline} gives the rates of each kernel.
\begin{table}[t]
  \setlength{\tabcolsep}{3pt}
  \caption{The fused kernels of one in-core step on one MI300A GPU: share of the time, rates, and arithmetic intensity, from rocprofv3 counters.}
  \label{tab:roofline}
  \begin{tabular}{@{}lrrrr@{}}
  \toprule
  kernel & time & \si{\tera\flop\per\second} & \si{\tera\byte\per\second} & FLOP/B \\
  \midrule
  flux in $z$ and combination & \SI{43.5}{\percent} & 6.7 & 2.68 & 2.5 \\
  flux in $x$ and $y$ & \SI{36.8}{\percent} & 14.0 & 1.57 & 8.9 \\
  $\Sigma$ source and first Jacobi iteration & \SI{11.9}{\percent} & 14.7 & 2.36 & 6.2 \\
  second Jacobi iteration & \SI{6.2}{\percent} & 10.1 & 1.76 & 5.8 \\
  periodic wrap & \SI{1.2}{\percent} & 0.8 & 2.16 & 0.4 \\
  \midrule
  all & & 10.5 & 2.17 & 4.8 \\
  \bottomrule
  \end{tabular}
\end{table}

\subsection{Reproducibility}\label{supp:exact}

The tests compare the whole store by a plane-ordered digest.
They cover $\tau = 1$--16, uneven last blocks, several tile sweeps, restarts, warm $\Sigma$, CFL time steps, both blocking schemes, and partial residency.
We checked each case via mutation testing.
Here, deleting a copy or shifting a range makes the tests fail.

\subsection{Huge pages}\label{supp:pages}

A program without I/O shows why the solver allocates its device state first and caps its working set.
In this program, one process per GPU allocates \SIrange{16}{104}{\gibi\byte} with \texttt{hipMalloc} and times a streaming and a scattered-read kernel.
A GPU runs \textit{slow} (below 0.85 of the scattered-read rate) when its allocation exceeds the free \SI{2}{\mebi\byte} huge pages on its node at the time of the allocation.
This condition held for 115 of 615~allocations on 17~nodes, and 96 of these ran slow.
The condition failed for the other 500~allocations, and none of these ran slow.
This pattern is consistent with small pages mapping the part of the allocation that the huge pages cannot hold.
\Citet{wahlgren2025dissecting} measured a matching dependence of MI300A GPU performance on physically contiguous memory through GPU TLB misses.
HPE and CINES report a slowdown of the same kind for HPL on MI300A nodes not compacted before the run~\cite{hautreux2025energy}.
AMD recommends proactive compaction for MI300A systems~\cite{amd2025mi300a}.
Every allocation came from the node of its own GPU.
Thus, placement on another APU is ruled out.
After the compaction that the system runs between jobs, a node had \SIrange{59}{121}{\gibi\byte} free in \SI{2}{\mebi\byte} huge pages.
About half the allocations of \SIrange{96}{104}{\gibi\byte} per GPU ran slow.
Allocations of \SI{80}{\gibi\byte} ran slow \SI{5}{\percent} of the time, and allocations of \SI{48}{\gibi\byte} or less never did.
The solver therefore allocates its device state before its pinned host buffers.
The working set of every rank is capped at what the node with the fewest free huge pages can hold.
Across 844 measured Tuolumne sockets, the working-set cap decreases from \SI{105}{\gibi\byte} on one node to about \SI{45}{\gibi\byte} for 256 or more nodes.
For one node, the cap costs about \SI{8}{\percent} per step against the full working set.
At scale, the cap sets $\tau$ (\mainref{sec:model-m}).

\section{Cost model}\label{supp:model}

\subsection{Measured run}\label{supp:modelval}

\Cref{tab:modelval-one,tab:modelval-many} list every run of \mainref{fig:modelval}.
They also list the scaling series of \mainref{fig:scaling}.
This series is left out of the figure because its working set is capped as at scale.
For each run, the tables give the time of a tile sweep from the cost model and as measured, and the I/O-to-compute ratio.
This ratio is the I/O time of a block divided by its computation time in the model.
No constant of the model is fitted to these runs.
Its components are measured on their own, and the geometry of the blocks follows the solver's loop bounds.
Here, oversubscription is as defined in \mainref{sec:intro}, and $\tau$ is the number of time steps that a block advances per time tile.
Unless stated otherwise, the runs use skewed tiling.
\begin{table}[t]
  \setlength{\tabcolsep}{3pt}
  \caption{Runs on one node: temporal blocking factor $\tau$, oversubscription, I/O-to-compute ratio (the horizontal axis of \mainref{fig:modelval}; above 1 the run is I/O-bound), and the time of a tile sweep from the cost model and measured.}
  \label{tab:modelval-one}
  \begin{tabular}{@{}lrrrrrr@{}}
  \toprule
  & & & & \multicolumn{2}{c}{\si{\second} per tile sweep} & \\
  \cmidrule(lr){5-6}
  Run & $\tau$ & Over. & Ratio & Model & Meas. & Error \\
  \midrule
  \multicolumn{7}{@{}l}{\textit{One node at $5.4\times$, ablation}} \\
  \quad no blocking, I/O in sequence & 1 & 5.4 & 65.37 & 251 & 248 & \SI{+1.3}{\percent} \\
  \quad no blocking, I/O overlapped & 1 & 5.4 & 35.02 & 145 & 144 & \SI{+0.9}{\percent} \\
  \quad overlapped tiling & 32 & 5.4 & 1.53 & 217 & 222 & \SI{-2.3}{\percent} \\
  \quad skewed & 32 & 5.4 & 1.27 & 144 & 151 & \SI{-4.5}{\percent} \\
  \quad skewed & 64 & 5.4 & 0.62 & 223 & 230 & \SI{-2.9}{\percent} \\
  \quad skewed, compressed & 64 & 5.4 & 0.15 & 215 & 224 & \SI{-4.1}{\percent} \\
  \multicolumn{7}{@{}l}{\textit{One node, fp32}} \\
  \quad skewed, fp32 & 48 & 9.0 & 0.69 & 268 & 276 & \SI{-2.7}{\percent} \\
  \quad skewed, fp32 & 64 & 9.0 & 0.52 & 356 & 367 & \SI{-3.0}{\percent} \\
  \quad skewed, fp32 & 32 & 21.8 & 1.04 & 444 & 485 & \SI{-8.4}{\percent} \\
  \quad skewed, fp32 & 48 & 21.8 & 0.69 & 635 & 645 & \SI{-1.5}{\percent} \\
  \quad skewed, fp32 & 64 & 21.8 & 0.52 & 846 & 861 & \SI{-1.7}{\percent} \\
  \quad overlapped tiling, fp32 & 32 & 21.8 & 1.27 & 690 & 714 & \SI{-3.3}{\percent} \\
  \quad skewed, fp32 & 32 & 10.9 & 1.04 & 227 & 247 & \SI{-8.1}{\percent} \\
  \quad skewed, fp32 & 48 & 10.9 & 0.69 & 323 & 328 & \SI{-1.5}{\percent} \\
  \quad skewed, fp32 & 64 & 10.9 & 0.52 & 429 & 436 & \SI{-1.6}{\percent} \\
  \quad overlapped tiling, fp32 & 32 & 10.9 & 1.27 & 349 & 361 & \SI{-3.2}{\percent} \\
  \multicolumn{7}{@{}l}{\textit{One node, compressed at 8 bits per value}} \\
  \quad fixed rate & 64 & 5.4 & 0.15 & 215 & 223 & \SI{-3.5}{\percent} \\
  \quad rate-allocated & 64 & 5.4 & 0.15 & 216 & 223 & \SI{-3.3}{\percent} \\
  \quad rate-allocated & 64 & 50 & 0.15 & 1939 & 1996 & \SI{-2.9}{\percent} \\
  \quad rate-allocated & 64 & 100 & 0.15 & 3872 & 4021 & \SI{-3.7}{\percent} \\
  \multicolumn{7}{@{}l}{\textit{One node, I/O capped below the Rabbit to emulate a slower device}} \\
  \quad fp32, \SI{0.25}{\giga\byte\per\second} & 64 & 0.6 & 28.00 & 881 & 903 & \SI{-2.4}{\percent} \\
  \quad fp32, \SI{0.5}{\giga\byte\per\second} & 64 & 0.6 & 14.00 & 441 & 452 & \SI{-2.6}{\percent} \\
  \quad fp32, \SI{1}{\giga\byte\per\second} & 64 & 0.6 & 7.00 & 220 & 227 & \SI{-2.9}{\percent} \\
  \quad fp32, \SI{2}{\giga\byte\per\second} & 64 & 0.6 & 3.50 & 110 & 114 & \SI{-3.4}{\percent} \\
  \quad fp32, \SI{4}{\giga\byte\per\second} & 64 & 0.6 & 1.75 & 56 & 58 & \SI{-2.0}{\percent} \\
  \quad fp32, \SI{8}{\giga\byte\per\second} & 64 & 0.6 & 0.88 & 37 & 39 & \SI{-6.0}{\percent} \\
  \bottomrule
  \end{tabular}
\end{table}
\begin{table}[t]
  \setlength{\tabcolsep}{3pt}
  \caption{Runs on several nodes, of the scaling series, and of the second code, as in \cref{tab:modelval-one}.}
  \label{tab:modelval-many}
  \begin{tabular}{@{}lrrrrrr@{}}
  \toprule
  & & & & \multicolumn{2}{c}{\si{\second} per tile sweep} & \\
  \cmidrule(lr){5-6}
  Run & $\tau$ & Over. & Ratio & Model & Meas. & Error \\
  \midrule
  \multicolumn{7}{@{}l}{\textit{1 to 16 nodes on one Rabbit, $512^2\times17{,}408$ cells per rank}} \\
  \quad fp32, 1 node & 64 & 2.7 & 0.62 & 118 & 122 & \SI{-2.6}{\percent} \\
  \quad fp32, 2 nodes & 64 & 2.7 & 0.92 & 133 & 135 & \SI{-2.0}{\percent} \\
  \quad fp32, 4 nodes & 64 & 2.7 & 1.37 & 177 & 198 & \SI{-10.4}{\percent} \\
  \quad fp32, 8 nodes & 64 & 2.7 & 1.87 & 263 & 265 & \SI{-0.8}{\percent} \\
  \quad fp32, 16 nodes & 64 & 2.7 & 1.63 & 233 & 243 & \SI{-4.1}{\percent} \\
  \quad compressed, 1 node & 64 & 2.7 & 0.15 & 111 & 115 & \SI{-4.0}{\percent} \\
  \quad compressed, 2 nodes & 64 & 2.7 & 0.23 & 122 & 125 & \SI{-2.7}{\percent} \\
  \quad compressed, 4 nodes & 64 & 2.7 & 0.34 & 123 & 127 & \SI{-3.0}{\percent} \\
  \quad compressed, 8 nodes & 64 & 2.7 & 0.46 & 137 & 141 & \SI{-2.8}{\percent} \\
  \quad compressed, 16 nodes & 64 & 2.7 & 0.40 & 137 & 141 & \SI{-2.5}{\percent} \\
  \multicolumn{7}{@{}l}{\textit{A full chassis, \SI{1.45}{\tera\byte} per node}} \\
  \quad fp32, 16 nodes & 64 & 9.1 & 1.61 & 705 & 640 & \SI{+10.2}{\percent} \\
  \quad compressed, 16 nodes & 64 & 36 & 0.40 & 1689 & 1721 & \SI{-1.9}{\percent} \\
  \multicolumn{7}{@{}l}{\textit{Scaling series: compressed, capped working set}} \\
  \quad 1 node & 24 & 36 & 0.39 & 549 & 610 & \SI{-10.0}{\percent} \\
  \quad 16 nodes & 24 & 36 & 0.52 & 660 & 699 & \SI{-5.6}{\percent} \\
  \quad 32 nodes & 24 & 36 & 0.78 & 661 & 720 & \SI{-8.3}{\percent} \\
  \quad 64 nodes & 24 & 36 & 1.16 & 766 & 761 & \SI{+0.7}{\percent} \\
  \quad 128 nodes & 24 & 36 & 1.16 & 766 & 770 & \SI{-0.5}{\percent} \\
  \quad 256 nodes & 24 & 36 & 1.15 & 760 & 788 & \SI{-3.6}{\percent} \\
  \multicolumn{7}{@{}l}{\textit{Second code: the acoustic wave equation, fp32}} \\
  \quad 1 node & 16 & 5.4 & 11.85 & 146 & 145 & \SI{+0.4}{\percent} \\
  \quad 1 node & 32 & 5.4 & 5.94 & 143 & 146 & \SI{-2.2}{\percent} \\
  \quad 1 node & 64 & 5.4 & 3.04 & 145 & 149 & \SI{-2.7}{\percent} \\
  \quad 1 node & 128 & 5.4 & 1.54 & 146 & 153 & \SI{-4.3}{\percent} \\
  \quad 1 node & 192 & 5.4 & 1.02 & 145 & 158 & \SI{-8.2}{\percent} \\
  \quad 1 node & 256 & 5.4 & 0.77 & 186 & 198 & \SI{-6.1}{\percent} \\
  \quad 1 node & 64 & 21.8 & 3.02 & 538 & 560 & \SI{-3.9}{\percent} \\
  \quad 1 node & 192 & 21.8 & 1.01 & 539 & 595 & \SI{-9.4}{\percent} \\
  \quad 1 node & 256 & 21.8 & 0.75 & 706 & 755 & \SI{-6.5}{\percent} \\
  \quad 16 nodes & 64 & 9.0 & 6.98 & 711 & 742 & \SI{-4.2}{\percent} \\
  \quad 16 nodes & 128 & 9.0 & 3.50 & 712 & 746 & \SI{-4.5}{\percent} \\
  \quad 16 nodes & 256 & 9.0 & 1.74 & 710 & 759 & \SI{-6.5}{\percent} \\
  \bottomrule
  \end{tabular}
\end{table}

\subsection{Model details}\label{supp:impl-model}

This section expands on \mainref{sec:model}.
The bands $w_{bt}$ of \mainref{eq:cb} follow from the loop bounds.
In a skewed tile sweep, block $b$ with $\ell_b$ interior planes ($\ell_b = \ell$ for all but the last block) computes $w_{bt} = \ell_b$ planes at each step $t = 1, \dots, \tau$.
The only exceptions are block~0 and the last block.
Block~0 recomputes its left edge and computes $\ell_0 + (\tau - 2t)R$ planes.
The last block computes $\ell_b + tR$ planes.
In overlapped tiling, step $t$ computes $w_{bt} = \ell_b + 2(\tau - t)R$ planes.
For a rank with a $512\times512$ cross-section, the kernels take \SI{89}{\micro\second} per plane per step at 64~planes and \SI{79.5}{\micro\second} from about 1000~planes up.
For cross-sections of $337\times337$ and $673\times673$, the kernels take \SI{40.0}{\micro\second} and \SI{117}{\micro\second} per plane per step, respectively.
Thus, the kernels are faster per cell on wider planes.
The exchange time of a plane is proportional to its edge length to within \SI{3}{\percent}.
In a streamed run, the kernels run \SIrange{1.5}{3.6}{\percent} slower per plane per step than in HBM.
In HBM, a load on the CPU cores alone slows them by \SI{3.3}{\percent}, while a load replaying the solver's I/O slows them by \SI{0.9}{\percent}.
This is because the CPU and GPU share the power budget of the APU.

For one node near balance, per-block traces at $5.4\times$ and $21.8\times$ separate the terms of \mainref{eq:sweep}.
For every block, each rank recorded its computation time and the time its reader and writer were busy (\texttt{SIGR\_TRACE\_BLOCKS=1}).
The wait for the reader and writer was also recorded.
For $5.4\times$ and $\tau = 64$, the trace measured \SI{3.67}{\second} of I/O and \SI{5.50}{\second} of computation per block.
The model predicts \SI{3.34}{\second} and \SI{5.42}{\second}, respectively.
At $\tau = 32$, the I/O took \SIrange{5.56}{5.65}{\second} per block against \SI{5.30}{\second} from the model.
Here, a rank that waits for its I/O delays the other ranks at the next exchange, so block times scatter.
Taking the larger of the measured computation and I/O for each block, not the larger of their means, increases the predicted time by \SIrange{1}{3}{\percent}.
For the tile sweep at $21.8\times$ and $\tau = 32$, the model is \SI{8.4}{\percent} below the measurement, and the scatter of block times adds nothing to this gap.
For this tile sweep, the trace measured \SI{5.07}{\second} of I/O and \SI{4.55}{\second} of computation per block against \SI{4.61}{\second} and \SI{4.43}{\second} from the model.

An A/B test on one node isolates the remaining gap.
The test replays the solver's I/O with fio, both alone and while the in-core kernels run.
The kernels are also run alone and while that I/O runs.
Each case is repeated 4~times in interleaved order.
While the kernels ran, the I/O ran at 0.931 of its rate alone (\SI{7}{\percent} slower).
The 4~repeats agreed to within \SI{0.1}{\percent}.
In contrast, the kernels ran no slower while the I/O ran.
The rate of the I/O alone (\SI{13.5}{\giga\byte\per\second}) matched the fio rate on a dedicated chassis.
Thus, other jobs on that Rabbit did not affect the test.
The cost model uses the rate of the I/O alone, and the solver's own computation slows its I/O by \SI{7}{\percent}.
This slowdown accounts for most of the remaining gap.
However, the traces ran on other Rabbits that other jobs shared.

For the 4-node weak-scaling run, the model is \SI{10.4}{\percent} below the measurement.
A trace of the same configuration on 4~nodes of another chassis takes \SI{13}{\percent} less time.
Its I/O is \SI{18}{\percent} faster than $S_{rw}(m)$.
Here, $S_{rw}(m)$ is measured with the first $m$ nodes of a chassis active.

Overlapped tiling reads $\ell + 2R\,\tau$ planes per block and writes $\ell$, so it reads 1.6 times as many planes as it writes.
After the writes ended, its reads continued alone for \SI{3.8}{\second} of each \SI{7.15}{\second} block.
One mixed rate for both reads and writes predicts \SI{5.94}{\second}.
In contrast, \mainref{eq:ib} shares the mixed rate while both run and uses the read rate after.
This predicts \SI{7.20}{\second}, and every overlapped run is then within \SIrange{2}{4}{\percent} of the model.

\section{Evaluation at scale and other storage tiers}\label{supp:eval}

\subsection{Projection to larger machines}\label{supp:projection}

This section expands on \mainref{sec:eval-scale}.
\Cref{tab:projection} gives projections of the cost model, not measurements.
They use the components and geometry of the cost model (\mainref{sec:model}) with skewed tiling.
The cap on the working set is applied at each node count.
Capacity is counted at the size of the stored slot, and every full chassis has 16~nodes per Rabbit.
This covers \num{1136} of the \num{1144}~nodes of Tuolumne and all \num{11264} of El Capitan.
\begin{table}[t]
  \caption{Cells held and time per step on all full chassis of Tuolumne and El Capitan, from the cost model; projections, not measurements.}
  \label{tab:projection}
  \begin{tabular}{@{}llrrr@{}}
  \toprule
  machine & storage & nodes & cells & \si{\second}/step \\
  \midrule
  Tuolumne & fp32 & 1136 & \num{7.5e13} & 31.1 \\
  Tuolumne & compressed & 1136 & \num{3.0e14} & 30.9 \\
  El Capitan & fp32 & 11264 & \num{7.4e14} & 31.1 \\
  El Capitan & compressed & 11264 & \num{3.0e15} & 30.9 \\
  \bottomrule
  \end{tabular}
\end{table}

\subsection{Parallel Lustre file system}\label{supp:lustre}

The global file system is Lustre on ZFS.
Its data are on hard drives (106 per storage target in 2~declustered-parity groups), and its metadata are on NVMe~\cite{harr2025rocks}.
We measure Lustre alongside the Rabbit because a solver without near-node flash would use it.
We stripe the files over all 28~storage targets and use \SI{64}{\mebi\byte} requests.
One node then reads \SI{5.3}{\giga\byte\per\second} from Lustre and writes \SI{1.55}{\giga\byte\per\second} with \texttt{O\_DIRECT}.
\Cref{tab:tiers} compares one node at $5.4\times$ oversubscription (\num{3.65e10} cells) with its state on the Rabbit and on the disk-backed Lustre.
The runs use skewed tiling at $\tau = 64$ and 8~plane slots (\SI{48}{\mebi\byte} in fp32) per request.
Runs with 2~tile sweeps are reported as their mean.
On the Rabbit, fp32 storage runs without a stall at 0.90 of in-core speed.
However, fp32 storage on Lustre stalls for \SI{377}{\second} of a \SI{620}{\second} tile sweep and runs at 0.33.
This is because the kernels need about \SI{7.5}{\giga\byte\per\second} per node at this $\tau$, and Lustre supplies \SI{2.8}{\giga\byte\per\second}.
Compressed storage at 8~bits per value on the Rabbit runs at 0.92.

\begin{table}[t]
  \caption{Time per tile sweep on one node with the state on its Rabbit or on Lustre, and the fraction of in-core speed.}
  \label{tab:tiers}
  \begin{tabular}{@{}llrr@{}}
  \toprule
  Storage & Tier & \si{\second} per tile sweep & Speed \\
  \midrule
  fp32 & Rabbit & 229.5 & 0.90 \\
  fp32 & Lustre & 619.6 & 0.33 \\
  compressed & Rabbit & 224.3 & 0.92 \\
  \bottomrule
  \end{tabular}
\end{table}

All \num{1144}~nodes of Tuolumne share Lustre, whereas each Rabbit serves only 16~nodes.
For all 16~nodes with the request pattern of the solver, Lustre moves \SI{28.0}{\giga\byte\per\second} of mixed reads and writes, whereas one Rabbit moves \SI{64.6}{\giga\byte\per\second}.
For fp32 storage at $\tau = 64$ on 16~nodes, a tile sweep takes \SI{286}{\second} with the state on Lustre and \SI{274}{\second} with the state on a Rabbit.
The I/O of these runs moves at about \SI{49}{\giga\byte\per\second} and \SI{51}{\giga\byte\per\second}, respectively.
Thus, Lustre supplies one chassis with about the bandwidth of one Rabbit.
Beyond one chassis, the Lustre bandwidth per node is at most \SI{28.0}{\giga\byte\per\second} divided by the node count, but every added chassis adds a Rabbit.

\subsection{A node with local flash}\label{supp:second}

The node of \mainref{sec:eval-second} has 8~AMD MI350X GPUs with \SI{288}{\giga\byte} of HBM each, two 128-core CPUs, and one \SI{30.7}{\tera\byte} NVMe drive formatted with XFS.
The solver is built for this GPU from the same source with OpenMPI 4.1.8 and UCX 1.18.1 for GPU-aware transport.
Each run has 8~ranks with a $512\times512$ cross-section and places 4 on each socket.
The runs use GPU-aware transport because halo exchange through host memory takes about twice the kernel time.
\Cref{tab:second-comp} lists the cost model components for this node.
Each component is measured individually for Tuolumne.
The runs store 5~fields, whereas the solver and the model size the working set for 6.
Thus, the block length of every run follows our model.
Without drive I/O, the kernels run at their in-core speed and \SI{10.5}{\percent} faster than with concurrent I/O; exchange time is unchanged.
For fp16 storage at $\tau = 144$, the time outside the computation decreases from \SI{26}{\second} per sweep to \SI{1.5}{\second} without the I/O.
For a domain 10 times as long, this time is \SI{23}{\second} with I/O and is thus spent on the pipeline's fill and drain.
The fill/drain model in \mainref{eq:fill} predicts \SI{26}{\second}.
The solver matches the CPU in every bit on this GPU.
For \num{8192}~planes per rank and fp32 storage at $\tau = 144$, a tile sweep takes \SI{148.5}{\second} and runs at 0.46 of in-core speed.
For fp16 storage at $\tau = 64$, a tile sweep takes \SI{60.7}{\second} and runs at 0.50.
The model predicts \SI{145.5}{\second} and \SI{63.6}{\second} for these runs, respectively.

\begin{table}[t]
  \caption{Components of the cost model on one 8-GPU MI350X node, per rank with a $512\times512$ cross-section (\cref{supp:second}).}
  \label{tab:second-comp}
  \begin{tabular}{@{}lr@{}}
  \toprule
  component & value \\
  \midrule
  kernels, per plane per step, 64 / 512 / \num{4096} planes & 50.6 / 46.0 / \SI{43.9}{\micro\second} \\
  exchange, per call & \SI{0.45}{\milli\second} \\
  exchange, per plane & \SI{12.8}{\micro\second} \\
  copy to / from the GPU & 57 / \SI{52}{\giga\byte\per\second} \\
  drive, read / write & 5.65 / \SI{6.64}{\giga\byte\per\second} \\
  drive, both at once & \SI{6.44}{\giga\byte\per\second} \\
  in-core speed, per cell per step & \SI{0.222}{\nano\second} \\
  \bottomrule
  \end{tabular}
\end{table}

\section{Storage precision and the codec}\label{supp:storage}

\subsection{Simulation ablation}\label{supp:precision}

\Cref{tab:precision-full} extends \mainref{tab:precision} to the Taylor--Green vortex and to fixed rate at 12~bits per value.
The Taylor--Green rows come from the vortex at Mach 1 and $t=9.6$ on 4~periods in $z$ ($128\times128\times512$ cells).
These runs are separate from the five-member series of \mainref{fig:tripdepth}.
Each statistic is its difference from the fp64 reference in multiples of the fp32 error of \mainref{sec:prec-trip}.
For the spectrum, this difference is the summed difference of the shell energies divided by their sum.
The blast rows are those of \mainref{tab:precision} on the same $128\times128\times512$ domain at $t=4.1$.
Fixed-rate and rate-allocated storage are those of \mainref{sec:prec-rd} at 8~bits per value.
The rate-allocated rows store $\Sigma$ at 3~bits.
The last row stores fixed rate at 12~bits per value (\SI{9}{\byte} per cell).
The bias correction is zfp's \texttt{ZFP\_ROUND\_LAST} mode and is applied in the decoder.

\begin{table*}[t]
  \caption{Difference from an fp64 reference with the state rounded to its storage format at each step or once every 16~steps: the Taylor--Green vortex in multiples of the fp32 error (absolute in the first row), blast waves as in \mainref{tab:precision}.}
  \label{tab:precision-full}
  \setlength{\tabcolsep}{5pt}
  \begin{tabular}{@{}llr rrr rrr@{}}
  \toprule
  & & & \multicolumn{3}{c}{Taylor--Green vortex} & \multicolumn{3}{c}{blast waves} \\
  \cmidrule(lr){4-6}\cmidrule(l){7-9}
  storage & rounded & \si{\byte}/cell & spectrum & KE & enstrophy & $L_1(\rho)$ & $L_1(p)$ & energy \\
  \midrule
  fp32 (baseline) & -- & 24 & \num{1.0e-5} & \num{5.3e-5} & \num{1.7e-6} & \num{9.7e-4} & \num{8.3e-4} & \num{1e-4} \\
  fp16 & every step & 12 & 12206$\times$ & 446$\times$ & 61129$\times$ & \num{1.1} & \num{1.3} & \num{2e-1} \\
  fp16 & every 16 steps & 12 & 74.9$\times$ & 0.2$\times$ & 238$\times$ & \num{5.9e-3} & \num{3.3e-3} & \num{3e-4} \\
  fixed rate & every step & 6 & 589$\times$ & 1.1$\times$ & 1280$\times$ & \num{1.1e-2} & \num{9.6e-3} & \num{1e-4} \\
  fixed rate & every 16 steps & 6 & 16.6$\times$ & 1.1$\times$ & 55.7$\times$ & \num{2.5e-3} & \num{2.0e-3} & \num{1e-4} \\
  rate-allocated & every step & 6 & 46.7$\times$ & 3.3$\times$ & 151$\times$ & \num{2.1e-3} & \num{1.9e-3} & \num{1e-4} \\
  rate-allocated & every 16 steps & 6 & 1.9$\times$ & 1.0$\times$ & 6.7$\times$ & \num{9.7e-4} & \num{8.3e-4} & \num{1e-4} \\
  fixed rate, 12 bits & every 16 steps & 9 & 1.0$\times$ & 1.0$\times$ & 2.7$\times$ & \num{9.9e-4} & \num{8.3e-4} & \num{1e-4} \\
  \bottomrule
  \end{tabular}
\end{table*}

\subsection{Rate-allocated codec}\label{supp:rd}

\textit{Format.}
A slot holds one field of one group of 4~planes in exactly the bytes of zfp at the nominal rate $R$.
The slot starts with a 4-bit code per transform block of $4\times4\times4$ values (\mainref{sec:prec-rd}), and 16~codes are packed to a 64-bit word.
The transform blocks follow back to back.
Transform block $j$ is stored in $c_j$ bits per value for $c_j\in\{0,2,3,4,5,6,7,8,10,12,14,16\}$.
Each transform block is plain fixed-rate zfp at its own rate.
The only exception is rate 0, which stores nothing and decodes to zero.
This is because zfp needs at least 9~bits per transform block for the exponent.
As in fixed rate, the decoder takes an exclusive prefix sum of the transform-block lengths and decodes each transform block in its own thread~\cite{noordsij2020parallelization}.
The file layout and the slot size are those of fixed rate.
A tile sweep thus moves the same bytes.

\textit{Allocation.}
For each transform block, the encoder forms the block-floating-point integers and transform of zfp.
It then counts the bits that the embedded coder of zfp spends on each bit plane.
The count of a bit plane has a closed form in the population count and the position of its highest set bit, so counting takes a few instructions per plane.
The rate $c$ ends at a fraction $f_c$ of bit plane $p_c$.
The error of keeping $p$ planes is $\sum_i w_i d_i(p)^2$.
Here, $d_i(p)$ is the dropped part of coefficient $i$, and $w_i$ is the energy of the inverse transform of a unit coefficient $i$.
The estimate for rate $c$ interpolates between $p_c$ and $p_c+1$ by $f_c$.
Against a trial encode and decode, the estimate of the error of a single transform block is off by a median of \SIrange{1.0}{1.4}{\deci\bel} and a 90th percentile of \SI{2.2}{\deci\bel}.
However, the allocation depends only on how the slopes rank around the threshold.
For the snapshots below at 8~bits per value with the minimum rate, the allocation from the estimate gives a PSNR \SIrange{0.05}{0.10}{\deci\bel} below the allocation from exact errors.
\Citet{auli2009distortion} evaluate distortion estimators for JPEG2000 by the same measure (\SI{0.07}{\deci\bel}).
The slope of each rate increment, the error saved per bit, is clamped to be non-increasing in the rate, so a transform block takes a prefix of its increments.
The clamp approximates the convex hull of the truncation points that PCRD-opt computes~\cite{taubman2000high}.
PCRD-opt would instead drop points off the hull and not lower their slopes.
The increments of all transform blocks of a slot go into a histogram of $\log_2$ slope with \num{2048}~bins of 1/32 octave.
The threshold of the slot is the lowest bin whose increments, taken from the steepest down, still fit the slot after the codes.
Every transform block takes the increment to the minimum rate of 4~bits per value.
Each slot has its own threshold.
Thus, bits are reallocated between the transform blocks of a slot but not between slots, and every slot stays at a fixed offset.
The histogram is the slope--byte table of JPEG2000 rate control~\cite{chang2003effective}.
A GPU encoder builds this table by the same accumulation and prefix sum before applying a threshold~\cite{martinez2017parallel}.
That encoder uses the table to stop encoding before its exact allocation.
Here, the threshold of the table is the allocation.

\textit{Slot split.}
With $\Sigma$ stored, the slot of a group holds 6~fields at $R$.
The encoder can then code $\Sigma$ at its own rate $r_\Sigma$ and the 5~flow fields at $(6R-r_\Sigma)/5$.
For $r_\Sigma=3$ and $R=8$, this is 9~bits per value.

\textit{Speed.}
We time the codecs on one MI300A with 1800~planes of $512\times512$ cells at 8~bits per value.
For groups of 4~planes, the fixed-rate encoder encodes at \SI{690}{\giga\byte\per\second} and decodes at \SI{426}{\giga\byte\per\second}.
The rate-allocated codec encodes at \SI{182}{\giga\byte\per\second} and decodes at \SI{413}{\giga\byte\per\second}.
The table scan takes two thirds of its encoding time.

\textit{Snapshots.}
We report the mean PSNR over the 5~conserved fields, each against its range, at 8~bits per value and the same bytes.
The snapshots are $128\times128\times512$ cells and include all groups.
For the Taylor--Green vortex at $t=2.4$, fixed rate and rate allocation give \SI{122.0}{\deci\bel} and \SI{127.6}{\deci\bel}, respectively.
The values at $t=9.6$ are \SI{80.3}{\deci\bel} and \SI{82.0}{\deci\bel}.
For the blast waves at $t=4.1$, they give \SI{98.8}{\deci\bel} and \SI{105.2}{\deci\bel}.